%% file: acl_latex.tex
\pdfoutput=1

\documentclass[11pt]{article}

\usepackage{acl}

\usepackage{times}
\usepackage{latexsym}
\usepackage{booktabs}
\usepackage{longtable}
\usepackage{pdflscape}
\usepackage{array}
\usepackage{multirow}
\usepackage{caption}
\usepackage{amsmath,amssymb}
\usepackage[most]{tcolorbox}
\tcbuselibrary{listings,skins,breakable}
\usepackage{fancyvrb}
\usepackage{fvextra}

\usepackage[T1]{fontenc}

\usepackage[utf8]{inputenc}

\usepackage{microtype}
\usepackage{marvosym}

\usepackage{graphicx}

\title{From AI Reviewers to Evidence Assistants: \\Quantifying the Human-AI Responsibility Boundary in Peer Review}

\author{
 \textbf{Zhouyang Wang\textsuperscript{1,3*}},
 \textbf{Qiujie Xie\textsuperscript{2,1*}},
 \textbf{Minjun Zhu\textsuperscript{2,1*}},
 \\
 \textbf{Shichen Li\textsuperscript{1,3}},
 \textbf{Shulin Huang\textsuperscript{1}},
 \textbf{Han Cui\textsuperscript{1}},
 \textbf{Yiran Ding\textsuperscript{1}},
 \textbf{Panzhong Lu\textsuperscript{1}},
  \\
 \textbf{Zhenhao Liu\textsuperscript{1}},
 \textbf{Fuchen Shen\textsuperscript{1}},
 \textbf{Junshu Pan\textsuperscript{1}},
 \textbf{Dalv Yin\textsuperscript{1}},
 \textbf{Ke Sun\textsuperscript{1}},
 \\
 \textbf{Zhiyuan Ning\textsuperscript{1}},
 \textbf{Yixuan Weng\textsuperscript{1}},
  \textbf{Peifeng Li\textsuperscript{3}},
 \textbf{Yue Zhang\textsuperscript{1}\textsuperscript{\Letter}}
\\
 \textsuperscript{1}Engineering School, Westlake University,
 \textsuperscript{2}Zhejiang University,
 \textsuperscript{3}Soochow University
\\
 \small{
 \textbf{*: Equal contribution}
 \textbf{\Letter : Correspondence author} \href{zhangyue@westlake.edu.cn}{(zhangyue@westlake.edu.cn)}
 }
}

\begin{document}

\maketitle

\begin{abstract}
The rapid growth of AI conference submissions is putting new pressure on peer review. AI reviewer systems are increasingly proposed as support, but prior work leaves unresolved what responsibility their outputs should carry when they can surface useful critiques yet remain risky as independent judgments. We frame this as a responsibility-boundary problem. 
Using 600 ICLR 2026 submissions, 2,231 human reviews, and 3,600 AI reviews, we operationalize this boundary through usable feedback, rating calibration, panel breadth, and grounded synthesis. AI can prepare critiques and organize evidence, while scoring, independent panel judgment, high-level synthesis, and final responsibility remain human-led. A GLM-5.2 validation on 100 NeurIPS 2022 papers with pre-ChatGPT reviews reproduces the workflow and calibration patterns. 
Motivated by this boundary, we develop \textbf{Review Copilot}, a workflow in which AI suggestions are inspected, edited, or rejected by human reviewers. In an initial controlled reviewer-in-the-loop study, Human+AI reviews improve actionability, evidence support, and professionalism relative to standalone baselines, while scores and recommendations remain human-authored. A user study of 275 reviewers across 411 papers further supports its practical usefulness. Together, these results support a review paradigm in which AI expands evidence-grounded critique while humans retain judgment, synthesis, and accountability.
\end{abstract}


\section{Introduction}
\input{sub_tex/intro}

\section{Related Work}

\input{sub_tex/related}
\begin{table*}[t]
\centering
\small
\setlength{\tabcolsep}{6pt}
\begin{tabular*}{\textwidth}{@{\extracolsep{\fill}}ccccccc@{}}
\toprule
Model & System & Acc & F1 & Actionable $\uparrow$ & Unsupported $\downarrow$ & Professionalism $\uparrow$ \\
\midrule
GPT-5.5 & DeepReviewer2 & \textbf{0.870} & \underline{0.901} & 0.386 & \textbf{0.095} & \underline{0.998} \\
GPT-5.5 & ReviewGrounder & \underline{0.805} & 0.863 & 0.791 & \underline{0.110} & \textbf{1.000} \\
GPT-5.5 & AgentReview & 0.538 & 0.638 & 0.576 & 0.225 & 0.992 \\
DeepSeek & DeepReviewer2 & 0.769 & \textbf{0.905} & 0.420 & 0.246 & 0.922 \\
DeepSeek & ReviewGrounder & 0.718 & 0.723 & \underline{0.848} & 0.143 & \textbf{1.000} \\
DeepSeek & AgentReview & 0.530 & 0.623 & \textbf{0.875} & 0.215 & 0.931 \\
\midrule
Human & -- & 0.726 & 0.711 & 0.770 & 0.379 & 0.938 \\
\bottomrule
\end{tabular*}
\caption{\textbf{Evaluation of human reviews and AI reviews generated by different combinations.} Acc and F1 compare review decisions with final paper outcomes.
We compute Actionable, Unsupported and Professionalism using an LLM-as-judge paradigm, with the prompt provided in the Appendix~\ref{app:judge-prompts}. 
}
\label{tab:rq1_decision_professional}
\vspace{-10pt}
\end{table*}

\section{Experimental Settings}
\label{sec:evalution_setting}


We construct the evaluation dataset from the full ICLR 2026 paper set crawled from OpenReview, including official reviews, reviewer ratings, and final decisions. We first partition papers by final decision into Oral, Poster, and Reject groups. Within each decision group, we divide papers into 0.5-point bins according to their mean official review rating and sample from these bins to obtain 200 papers per decision group. This design keeps the corpus balanced across outcomes while retaining papers across the rating spectrum, including both clear and borderline cases.


To generate the AI reviews, we treat each reviewer as a pairing of a foundation model and a review workflow, allowing us to separate model-level effects from workflow-level effects. For each paper, we generate six AI reviews by pairing each foundation model with each workflow. The foundation models are GPT-5.5 \citep{openai2026gpt55} and DeepSeek-V4-Pro \citep{deepseek2026v4}; the review workflows are DeepReviewer-2.0 \citep{weng2026deepreviewer20traceableagentic}, ReviewGrounder \citep{li2026reviewgrounderimprovingreviewsubstantiveness}, and AgentReview \citep{jin2024agentreview}. We normalize all generated reports into a shared review schema consisting of Summary, Strengths, Weaknesses, Questions, Rating, and Decision. The final corpus contains 2,231 human reviews and 3,600 AI reviews.

For cross-setting validation, we additionally sample 100 NeurIPS 2022 papers with 358 official reviews written before ChatGPT's public release, providing an earlier human-review reference from a different venue and review culture. We use GLM-5.2 \citep{zeng2026glm} while keeping the three workflows, shared output schema, parsing procedure, and evaluation metrics fixed.


\section{Responsibility Boundaries of AI in human-AI review paradigm}
\label{sec:responsibility-boundaries}

\subsection{Review Usability}

\input{sub_tex/rq_1}

\subsection{Rating Calibration}
\label{subsec:rating}
\input{sub_tex/rq_2}
\subsection{Perspective Breadth}
\label{subsec:perspective-breadth}
\input{sub_tex/rq_3}

\subsection{Grounded Synthesis}
\label{sec:grounded-synthesis}

\input{sub_tex/rq_4}
\section{Exploring the New Paradigm of Human-AI Review}
\label{sec:human-transfer}

Building on Section~\ref{sec:responsibility-boundaries}, we operationalize this boundary in a controlled Review Copilot study, where AI supports paper-grounded fact collection, relevant-context organization, and candidate critique structuring under human control rather than generating a rating or decision.

\begin{figure}[t]
\centering
\includegraphics[width=1\linewidth]{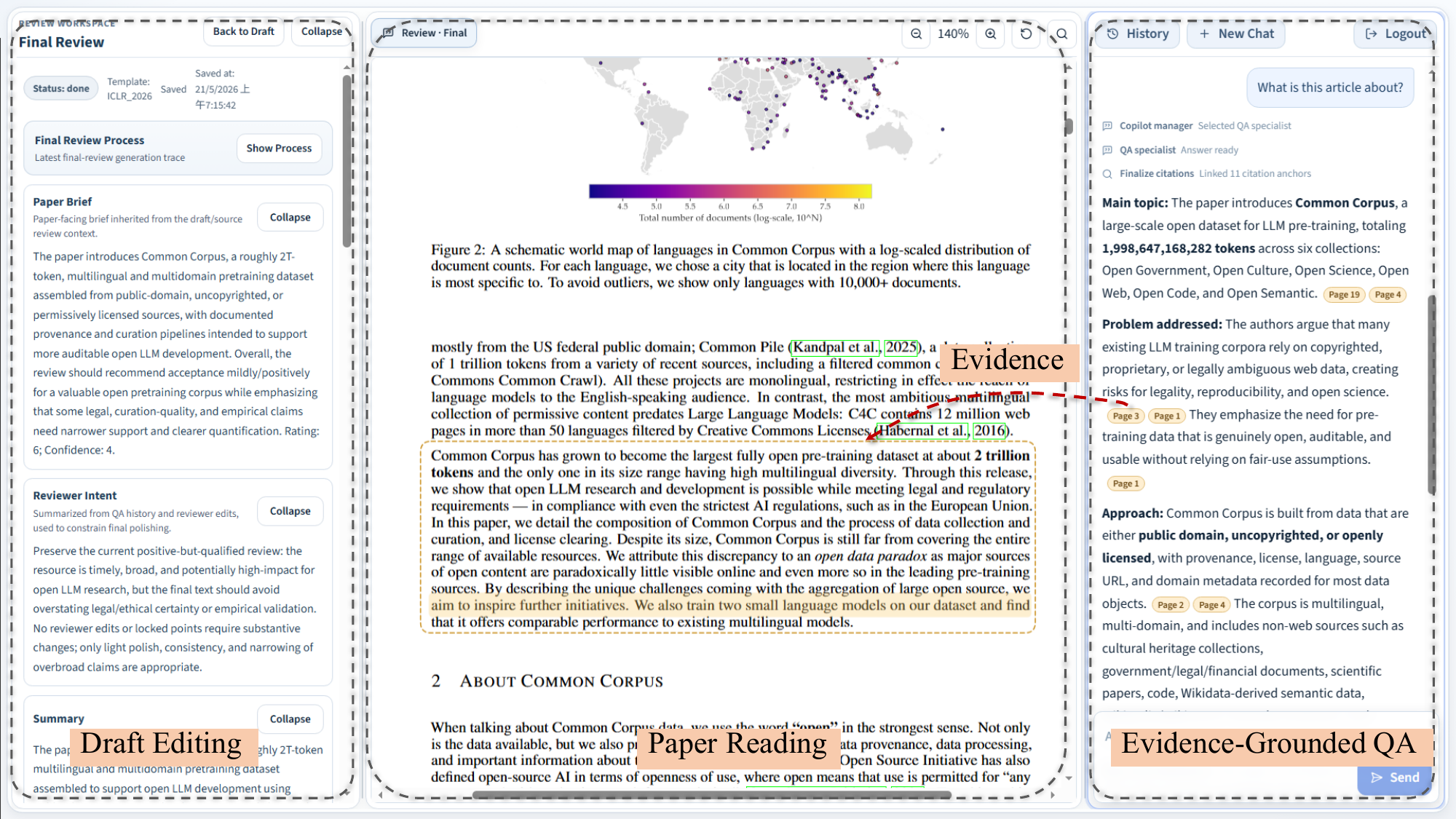}
\caption{Review Copilot workspace used in the controlled review study. 
The interface integrates paper reading, evidence-grounded QA, draft editing, evidence inspection, allowing reviewers to inspect AI suggestions before incorporating them into the final report.
}
\vspace{-6pt}
\label{fig:copilot-interface}
\end{figure}

As shown in Figure~\ref{fig:copilot-interface}, Review Copilot implements an evidence-grounded assistance workflow. Reviewers ask questions while reading the paper, and the system returns paper-grounded answers with supporting evidence. Reviewers then inspect these answers, revise candidate critique points, and decide which content enters the final review. The system is prohibited from providing official scores, so the final review, score, and recommendation remain human-authored. Finally, we conduct an user study to evaluate whether this workflow improves the final review artifact while preserving human-led scoring, active reviewer mediation, and evidence-supported synthesis.


\subsection{Experimental Setup}
\label{sec:study-setup}



We invited 10 anonymized, experienced AI-conference reviewers. We sampled 40 papers from the 600-paper ICLR 2026 evaluation set, balanced between accepted and rejected papers. Each reviewer completed four reviews in Review Copilot, yielding 40 Human+AI reviews. All reviewers used the same assisted workflow, with protocol details reported in Appendix~\ref{app:human-study-materials}, allowing us to compare their final reviews with the human and AI-only baselines.
To keep this comparison model-controlled, Review Copilot uses GPT-5.5 as its underlying model, and the AI-only baselines in this section are averaged over the three GPT-5.5 workflow conditions.



\subsection{Professional Gains Under Human Control}
\label{sec:professional-transfer}

We first test whether AI-generated material can improve review writing without transferring review responsibility to AI. 
In Review Copilot, reviewers use AI answers and candidate critique points only as intermediate material; the final review is written, revised, and submitted by the human reviewer.

Table~\ref{tab:human-ai-professional-transfer} shows a clear artifact-level gain. 
Human+AI reviews are more actionable than both human-only and AI-only reviews, with an actionability score of 0.9516. 
They also contain far less unsupported content than human-only reviews (0.0185 vs. 0.1942) and reach the highest professionalism score. 
Meanwhile, their decision agreement remains close to the human baseline rather than following an autonomous AI decision pattern.


\begin{table}[t]
\centering
\small
\setlength{\tabcolsep}{2pt}
\begin{tabular*}{\linewidth}{@{\extracolsep{\fill}}lccccc@{}}
\toprule
Group & Acc. $\uparrow$ & F1 $\uparrow$ & Act. $\uparrow$ & Unsup. $\downarrow$ & Prof. $\uparrow$ \\
\midrule
AI & 0.742 & 0.739 & 0.634 & \underline{0.097} & \underline{0.995} \\
Human & \textbf{0.831} & \textbf{0.831} & \underline{0.769} & 0.194 & 0.956 \\
Human+AI & \underline{0.800} & \underline{0.800} & \textbf{0.952} & \textbf{0.019} & \textbf{1.000} \\
\bottomrule
\end{tabular*}
\caption{Human-AI cooperation improves review artifact quality in actionability and professionalism.
}
\label{tab:human-ai-professional-transfer}
\end{table}


\subsection{Score Responsibility Remains Human-Led}
\label{sec:human-led-score-use}

Section~\ref{subsec:rating} showed that AI-only ratings are poorly calibrated: they shift upward and use a compressed score range. Review Copilot therefore does not provide an official score or recommendation; reviewers enter the score themselves. Table~\ref{tab:human-led-score-use} shows that Human+AI scores do not follow the AI-only rating pattern. 
Human+AI scores have a much smaller mean shift (+0.14) and a less compressed scale (Scale Ratio = 0.74) than AI-only scores. 
Their MAE is also slightly lower than both AI-only and human-only scores.
These results support the intended responsibility allocation. 
AI can assist the construction of written feedback, but the score should remain a human process signal. 
Review Copilot improves the review artifact without carrying AI-generated ratings into the decision pipeline.


\begin{table}[t]
\centering
\small
\setlength{\tabcolsep}{1.8pt}
\begin{tabular*}{\linewidth}{@{\extracolsep{\fill}}llccc@{}}
\toprule
Source & Score Source & MAE $\downarrow$ & Mean Shift $\downarrow$ & Scale Ratio \\
\midrule
AI & AI & 1.19 & +0.85 & 0.44 \\
Human & Human & 1.15 & 0.00 & 1.00 \\
Human+AI & Human & 1.11 & +0.14 & 0.74 \\
\bottomrule
\end{tabular*}
\caption{
Human-led scoring avoids AI-only rating distortions. Shift: mean rating offset from the human baseline; Scale Ratio: ratio between each source's rating standard deviation and the human rating standard deviation.
}
\label{tab:human-led-score-use}
\end{table}


\subsection{Critique Formation Remains Human-Led}
\label{sec:artifact-mediation}

\begin{table}[t]
\centering
\small
\setlength{\tabcolsep}{4pt}
\begin{tabular*}{\linewidth}{@{\extracolsep{\fill}}lrrrr@{}}
\toprule
Artifact & Accepted & Edited & Rejected & Med./Review \\
\midrule
Summary & 9 & 31 & 0 & 0.78 \\
Strengths & 64 & 84 & 9 & \textbf{2.33} \\
Weaknesses & 77 & 73 & 12 & \underline{2.13} \\
Questions & 129 & 56 & 15 & 1.78 \\
\bottomrule
\end{tabular*}
\caption{Reviewer mediation of AI artifacts. Med./Review reports the average number of artifacts edited or rejected per final review.}
\label{tab:artifact-mediation}
\end{table}

We next examine whether AI suggestions enter the final review unchanged or are actively mediated by reviewers. 
In Review Copilot, AI-generated content is only candidate material: reviewers may accept, revise, or reject each point before finalization. We use interaction logs to measure this process.
Table~\ref{tab:artifact-mediation} shows that reviewers do not passively copy AI outputs. 
They revise most summaries and frequently edit or reject critique-bearing points, especially strengths and weaknesses. 
This mediation was not prompted as a requirement to add new critique. Reviewers were instructed to treat Review Copilot as optional assistance and could add, delete, rewrite, or lock points reflecting their own judgment (Appendix~\ref{app:human-study-materials}). Thus, the observed edits and rejections indicate reviewer-authored critique formation rather than passive filtering of AI output.

We also examine whether this mediation preserves panel breadth. Using the same embedding pipeline, we measure within-paper similarity among 46 Human+AI final reviews sampled from papers with multiple assisted final reviews in the separate large-scale Review Copilot usage study. Summary sections remain relatively similar, whereas the evaluative sections are less similar than their AI-only counterparts. This pattern is consistent with reviewers selecting and rewriting candidate concerns rather than treating AI outputs as additional panel voices (Appendix~\ref{app:review-similarity}, Table~\ref{tab:human-ai-final-sim}).


\subsection{Grounded Synthesis in Human-AI Review}
\label{sec:support-scaled-grounded-synthesis}

\input{sub_tex/rq5.5-v2.tex}

\paragraph{Complementary Usage Evidence.} Beyond the controlled comparison, a separate observational usage study aggregates feedback from 275 reviewers across 411 papers. Of 2,011 valid interaction-level responses, 1,878 (93.4\%) were marked helpful; among the 15 respondents who answered the future-use question, 14 (93.3\%) indicated that they would use the system again. We report this as complementary evidence of practical use, while the controlled comparison above remains the basis for artifact-level quality claims (Appendix~\ref{app:copilot-large-scale}).

\section{Conclusion}

We studied AI-assisted peer review as a responsibility-boundary problem. Across human and AI reviews, we found that current review agents produced professional, actionable, and information-rich artifacts, but their scores remained system-dependent, their reports added limited independent panel breadth, and their grounded critiques still required human adjudication. These findings support a bounded role for AI in peer review: AI should assist reviewers by collecting paper-grounded evidence, organizing candidate concerns, and improving feedback under human control, rather than acting as an autonomous reviewer. Scoring, synthesis, panel judgment, and final responsibility should remain human-led.

\section*{Author Contributions}

Zhouyang Wang conducted the experiments and contributed to writing the manuscript. Qiujie Xie developed the core idea, contributed to manuscript writing, and coordinated the project. Minjun Zhu conducted the experiments, contributed to manuscript writing, and participated in project coordination. Yue Zhang supervised the project and provided comprehensive guidance and feedback throughout all stages of the research.

\section*{Limitations}

The main corpus comes from ICLR 2026, whose submission pool, rating conventions, review form, and decision process may differ from those of other venues. The LLM-as-judge audits depend on judge-model behavior and evidence retrieval quality, while embedding-based diversity and synthesis metrics cannot fully separate useful disagreement from noise or plausible critique from correct critique. We also evaluate only two foundation models, three agentic workflows, and a reviewer-in-the-loop study with 10 reviewers and 40 assisted reviews; broader deployment claims therefore require replication across venues, fields, reviewer populations, model families, interfaces, and policy settings.

\section*{Acknowledgments}

This work is supported by the National Natural Science Foundation of China (Grant No.~62336006); the National Natural Science Foundation of China Key Project (Grant No.~625B2152, ``Research on Evaluation Paradigms and Closed-Loop Optimization Mechanisms for the Automated Discovery of AI Algorithms''); and the 2025 Dean's Special ``PhD Student Project'' (Grant No.~WU2025D007) of the School of Engineering, Westlake University.

\section*{Ethical Considerations}

This work studies AI assistance in a high-stakes peer-review setting, and its results should not be used to justify autonomous AI reviewing. The central ethical risk is not the presence of AI assistance itself, but allowing generated artifacts to acquire reviewer authority without disclosure, verification, or accountability. Any deployment of systems like the ones studied here should preserve reviewer and area-chair responsibility, disclose AI assistance when required by venue policy, and prevent AI-generated scores or text from entering the decision process without human inspection. Our analyses use review-process data in aggregate rather than to evaluate individual authors or reviewers. In the reviewer-in-the-loop study, interaction logs are used to study workflow mediation, not reviewer ability. Future releases of data, prompts, logs, or model outputs should remove identifying information and respect venue policies on manuscript confidentiality, reviewer anonymity, and third-party model use.


\bibliography{anthology,custom}

\appendix
\clearpage

\section{License For Artifacts}
\label{app:artifact-license}

The artifacts associated with this work include evaluation code, analysis scripts, evaluation prompts, derived statistics, generated AI-review outputs, and Review Copilot study materials. The evaluation prompts used for the LLM-as-judge audits are included in Appendix~\ref{app:judge-prompts}; code and scripts will be released under the license specified in the public repository. OpenReview-derived materials, including manuscript PDFs, official reviews, ratings, and decisions, remain subject to OpenReview and venue terms. We therefore do not redistribute raw submissions, raw reviewer text, reviewer identities, or other sensitive metadata. Where policy permits, we release only paper identifiers, derived aggregate statistics, and scripts needed to reproduce the analyses from authorized data access. 

Generated AI reviews and Review Copilot logs may contain manuscript-specific or reviewer-interaction information, so any release of these artifacts will be limited to de-identified, policy-compliant examples or aggregate statistics. Users of the artifacts are responsible for respecting venue policies on manuscript confidentiality, reviewer anonymity, third-party model use, and disclosure of AI assistance.

\section{Statistics on Review Loads}
\label{sec:statistics}


The average review load is uniformly calculated as
\[
\mathrm{AvgReviewLoad}
=
\frac{\mathrm{Submissions} \times 3}{\mathrm{Reviewers}} .
\]
For ICLR 2026, the official average review load is used. For years in which the number of reviewers is not publicly available, the value is kept as ``-''.
Table~\ref{tab:conference-review-load} reports the resulting conference-level statistics.

\begin{table*}[t]
\centering
\small
\setlength{\tabcolsep}{5pt}
\renewcommand{\arraystretch}{1.12}
\resizebox{\textwidth}{!}{%
\begin{tabular}{l c r r c c l}
\toprule
\textbf{Conference} &
\textbf{Year} &
\textbf{Submissions} &
\textbf{Reviewers} &
\textbf{AC / SAC} &
\textbf{Avg. Load} &
\textbf{Source} \\
\midrule

\multirow{4}{*}{\textbf{ACL}}
& 2022 & 3,378 & 2,323  & 363 / 82    & 4.36 & \citet{muresan2022proceedings} \\
& 2023 & 4,864 & 4,490  & 438 / 70    & 3.25 & \citet{rogers2023proceedings} \\
& 2024 & 4,835 & 4,209  & 718 / 72    & 3.45 & \citet{ku2024proceedings} \\
& 2025 & 8,360 & 11,720 & 1,937 / 169 & 2.14 & \citet{che2025proceedings} \\

\midrule
\multirow{4}{*}{\textbf{EMNLP}}
& 2022 & 4,190 & 3,828  & 297 / 70    & 3.28 & \citet{goldberg2022emnlp} \\
& 2023 & 4,909 & 4,094  & 458 / 85    & 3.60 & \citet{bouamor2023emnlp} \\
& 2024 & 6,395 & 10,309 & 1,458 / 99  & 1.86 & \citet{alonaizan2024emnlp} \\
& 2025 & 8,174 & 13,048 & 1,989 / 168 & 1.88 & \citet{christodoulopoulos2025emnlp} \\

\midrule
\multirow{5}{*}{\textbf{ICLR}}
& 2022 & 3,391  & 5,507  & 394 / 20    & 1.85 & \citet{iclr2022factsheet} \\
& 2023 & 4,938  & 5,734  & 413 / 40    & 2.58 & \citet{iclr2023factsheet} \\
& 2024 & 7,262  & 8,950  & 624 / 60    & 2.43 & \citet{iclr2024factsheet} \\
& 2025 & 11,603 & 18,325 & 823 / 71    & 2.60 & \citet{iclr2025factsheet} \\
& 2026 & 19,525 & 21,674 & 1,634 / 79  & 4.22 & \citet{iclr2026factsheet} \\

\midrule
\multirow{4}{*}{\textbf{NeurIPS}}
& 2022 & 10,411 & 10,406 & 742 / 82     & 3.00 & \citet{neurips2022factsheet} \\
& 2023 & 12,343 & 12,974 & 968 / 98     & 2.86 & \citet{neurips2023factsheet} \\
& 2024 & 15,671 & 13,640 & 1,393 / 195  & 3.45 & \citet{neurips2024factsheet} \\
& 2025 & 21,575 & 21,921 & 1,985 / 240  & 2.95 & \citet{neurips2025factsheet} \\

\midrule
\multirow{5}{*}{\textbf{ICML}}
& 2022 & 5,630  & 7,403  & 281 / 53     & 2.27 & \citet{icmlopenaccept} \\
& 2023 & 6,358  & 6,053  & 504 / 47     & 3.15 & \citet{icmlopenaccept} \\
& 2024 & 9,473 & 7,474 & 492 / 97 & 3.76 & Fact sheet \citep{icml2024factsheet} \\
& 2025 & 12,107 & 10,943 & 1,161 / 155 & 3.32 & Fact sheet \citep{icml2025factsheet} \\
& 2026 & 23,918 & --     & --           & --   & \citet{icmlopenaccept} \\

\bottomrule
\end{tabular}
}
\caption{Submission and reviewing statistics of major conferences.}
\label{tab:conference-review-load}
\end{table*}

\section{LLM-as-Judge Prompts for Review Usability}
\label{app:judge-prompts}
\input{sub_tex/app_judge_prompts}

\section{Review Similarity and Diversity Details}
\label{app:review-similarity}

This appendix reports the detailed similarity statistics behind Table~\ref{tab:diversity}. We use the section-level cosine similarity $s_{ij}^{(p,k)}$ defined in Section~\ref{subsec:perspective-breadth} and aggregate it as follows. Human Sim. averages $s_{ij}^{(p,k)}$ over within-paper human-human reviewer pairs and then across papers. AI Sim. averages the 15 AI configuration-pair types formed by the six AI configurations. 

Finally, we define $\Delta$ as AI Sim. $-$ Human Sim., and $\Delta$ F--M as the mean similarity of same-framework, cross-model pairs minus the mean similarity of same-model, cross-framework pairs.

Tables~\ref{tab:human-sim} and~\ref{tab:ai-sim} use the same reporting schema. The unit column indicates whether the distribution is computed over human reviewer pairs or over AI configuration-pair means; $n$ reports the number of such units. Configuration abbreviations use the model prefix G for GPT-5.5 and D for DeepSeek-V4-Pro, followed by ARev for AgentReview, DRev for DeepReviewer2, and RGrd for ReviewGrounder. For example, D-RGrd denotes DeepSeek-V4-Pro with ReviewGrounder.

\begin{table}[htbp]
\centering
\footnotesize
\setlength{\tabcolsep}{2pt}
\begin{tabular*}{\linewidth}{@{\extracolsep{\fill}}lccccc@{}}
\toprule
Section & Unit & $n$ & Mean & Std. & Range \\
\midrule
Summary & Human pairs & 3442 & 0.815 & 0.085 & 0.421--0.974 \\
Strengths & Human pairs & 3442 & 0.648 & 0.109 & 0.274--0.926 \\
Weaknesses & Human pairs & 3442 & 0.631 & 0.102 & 0.223--0.863 \\
Questions & Human pairs & 3442 & 0.503 & 0.149 & 0.121--1.000 \\
\bottomrule
\end{tabular*}
\caption{Human-human similarity distribution by section. The distribution unit is an within-paper pair of human reviews.}
\label{tab:human-sim}
\end{table}

\begin{table}[htbp]
\centering
\footnotesize
\setlength{\tabcolsep}{2pt}
\begin{tabular*}{\linewidth}{@{\extracolsep{\fill}}lccccc@{}}
\toprule
Section & Unit & $n$ & Mean & Std. & Range \\
\midrule
Summary & Config. pairs & 15 & 0.835 & 0.037 & 0.780--0.905 \\
Strengths & Config. pairs & 15 & 0.835 & 0.033 & 0.766--0.889 \\
Weaknesses & Config. pairs & 15 & 0.835 & 0.041 & 0.749--0.912 \\
Questions & Config. pairs & 15 & 0.776 & 0.050 & 0.673--0.862 \\
\bottomrule
\end{tabular*}
\caption{AI-AI similarity distribution by section. The distribution unit is one of the 15 AI configuration-pair means.}
\label{tab:ai-sim}
\end{table}

\begin{table}[htbp]
\centering
\footnotesize
\setlength{\tabcolsep}{2pt}
\begin{tabular*}{\linewidth}{@{\extracolsep{\fill}}>{\raggedright\arraybackslash}p{0.34\linewidth}cccc@{}}
\toprule
Configuration & Summary & Strengths & Weak. & Quest. \\
\midrule
G-ARev & 0.856 & 0.852 & 0.841 & 0.742 \\
G-DRev & 0.812 & 0.804 & 0.790 & 0.688 \\
G-RGrd & 0.895 & 0.837 & 0.826 & 0.744 \\
D-ARev & 0.817 & 0.864 & 0.850 & 0.764 \\
D-DRev & 0.832 & 0.800 & 0.795 & 0.676 \\
D-RGrd & 0.918 & 0.818 & 0.796 & 0.707 \\
\bottomrule
\end{tabular*}
\caption{AI-human centroid similarity by configuration and section. Each value compares an AI section with the centroid of the human reviews for the same paper.}
\label{tab:ai-human}
\end{table}

\begin{table}[htbp]
\centering
\footnotesize
\begin{tabular*}{\linewidth}{@{\extracolsep{\fill}}lcccc@{}}
\toprule
Section & Same F. & Same M. & Cross & $\Delta$ \\
\midrule
Summary & 0.891 & 0.825 & 0.817 & +0.066 \\
Strengths & 0.856 & 0.839 & 0.820 & +0.016 \\
Weaknesses & 0.857 & 0.835 & 0.822 & +0.021 \\
Questions & 0.832 & 0.767 & 0.758 & +0.065 \\
\bottomrule
\end{tabular*}
\caption{Framework-versus-model decomposition. Same F. denotes same framework across models; Same M. denotes same model across frameworks; Cross denotes different frameworks and different models. $\Delta$ is Same F. $-$ Same M.}
\label{tab:framework-model}
\end{table}

\subsection{Human+AI Final-Review Similarity}
\label{app:human-ai-similarity}

The AI-only analysis in Section~\ref{subsec:perspective-breadth} examines whether multiple generated reviews provide independent panel perspectives. We additionally examine whether reviewer mediation preserves this breadth in the final Human+AI reviews.

Using the same section-level embedding pipeline, we compute within-paper similarity among 46 Human+AI final reviews sampled from papers with multiple assisted final reviews in the separate large-scale Review Copilot usage study. Table~\ref{tab:human-ai-final-sim} reports the mean pairwise cosine similarity for Summary, Strengths, Weaknesses, and Questions. The AI-only values in Table~\ref{tab:diversity} provide the corresponding comparison reference.

\begin{table}[t]
\centering
\small
\setlength{\tabcolsep}{4pt}
\begin{tabular*}{\linewidth}{@{\extracolsep{\fill}}lc@{}}
\toprule
Section & Human+AI Similarity \\
\midrule
Summary & 0.895 \\
Strengths & 0.828 \\
Weaknesses & 0.768 \\
Questions & 0.721 \\
\bottomrule
\end{tabular*}
\caption{Within-paper semantic similarity among 46 Human+AI final reviews sampled from the separate large-scale Review Copilot usage study. Similarity is computed with the same embedding pipeline used for the human-only and AI-only comparisons. This subset is distinct from the controlled 10-reviewer, 40-paper comparison.}
\label{tab:human-ai-final-sim}
\end{table}

The pattern in Table~\ref{tab:human-ai-final-sim} differs from the AI-only comparison in Table~\ref{tab:diversity}. Summary sections remain relatively similar, as reviewers are expected to describe the same paper. The evaluative sections show lower similarity than the corresponding AI-only results, indicating that reviewer editing and selection preserve more differentiated readings of the paper.

This result complements the interaction-log analysis in Section~\ref{sec:artifact-mediation}: AI suggestions can enter the workflow as candidate material, but the final review is shaped by reviewer-specific selection and rewriting rather than by simply adding another AI panel voice.

\section{Additional Validation Results}
\label{app:additional-validation}

\subsection{NeurIPS 2022 Review Quality}
\label{app:neurips-rq1}

The primary evaluation uses ICLR 2026 reviews. To examine whether the review-quality patterns depend on this venue and review era, we repeat the analysis on 100 NeurIPS 2022 papers with 358 official reviews. The NeurIPS reviews were written before the public release of ChatGPT, providing an earlier human-review reference from a different review culture.

We use GLM-5.2 with the same three review workflows, output schema, parsing procedure, and evaluation metrics as in the primary setting. Table~\ref{tab:neurips-rq1} reports decision alignment, actionability, evidence support, and professionalism for the three AI workflows and the human baseline.

\begin{table*}[t]
\centering
\small
\setlength{\tabcolsep}{5pt}
\begin{tabular*}{\textwidth}{@{\extracolsep{\fill}}llccccc@{}}
\toprule
Model & Workflow & Acc. $\uparrow$ & F1 $\uparrow$
& Actionable $\uparrow$ & Unsupported $\downarrow$
& Professionalism $\uparrow$ \\
\midrule
GLM-5.2 & DeepReviewer
& 0.880 & 0.920 & 0.356 & 0.113 & 0.910 \\

GLM-5.2 & ReviewGrounder
& 0.840 & 0.904 & 0.694 & 0.077 & 1.000 \\

GLM-5.2 & AgentReview
& 0.490 & 0.514 & 0.818 & 0.135 & 0.963 \\

Human & Official reviews
& 0.779 & 0.848 & 0.737 & 0.339 & 0.947 \\
\bottomrule
\end{tabular*}
\caption{Review quality on 100 NeurIPS 2022 papers using GLM-5.2
under three review workflows. The official reviews were written before
the public release of ChatGPT.}
\label{tab:neurips-rq1}
\end{table*}

Table~\ref{tab:neurips-rq1} reproduces the workflow specialization observed in the primary evaluation. DeepReviewer remains stronger on decision alignment, while ReviewGrounder and AgentReview produce more actionable AI feedback. ReviewGrounder also provides the strongest evidence support under the Unsupported diagnostic, and all three workflows maintain high professionalism.

The result provides a cross-venue and pre-ChatGPT validation of the capability differences discussed in Section~\ref{sec:responsibility-boundaries}.

\subsection{NeurIPS 2022 Rating Calibration}
\label{app:neurips-rq2}

We use the mean official human rating for each paper as the paper-level reference, following the calibration procedure in Section~\ref{subsec:rating}. The same definitions of MAE, mean shift, and scale ratio are applied without changing the rating scale or parsing procedure.

\begin{table}[t]
\centering
\small
\setlength{\tabcolsep}{4pt}
\begin{tabular*}{\linewidth}{@{\extracolsep{\fill}}lccc@{}}
\toprule
Source & MAE $\downarrow$ & \shortstack{Mean Shift\\$\rightarrow 0$} & \shortstack{Scale Ratio\\$\rightarrow 1$} \\
\midrule
AI-only (GLM-5.2) & 0.802 & 0.226 & 0.634 \\
Human & 0.741 & 0.000 & 1.000 \\
\bottomrule
\end{tabular*}
\caption{Rating calibration on the 100-paper NeurIPS 2022 validation
set. The official reviews predate the public release of ChatGPT.}
\label{tab:neurips-rq2}
\end{table}

As shown in Table~\ref{tab:neurips-rq2}, the earlier NeurIPS 2022 setting exhibits the same directional mismatch as the ICLR 2026 analysis. AI-only ratings show larger error, a positive shift, and a compressed scale relative to the human reference. The calibration gap therefore persists when the human reviews predate the public release of ChatGPT and when the underlying foundation model is changed to GLM-5.2.

\subsection{Topic-Level Rating Calibration}
\label{app:topic-calibration}

We further examine whether rating calibration varies across research topics. We retain only topics with at least 30 papers and average the six original model--workflow configurations within each topic. Table~\ref{tab:topic-calibration} reports the resulting MAE, mean shift, and Spearman correlation.

\begin{table*}[t]
\centering
\small
\setlength{\tabcolsep}{5pt}
\begin{tabular*}{\textwidth}{@{\extracolsep{\fill}}p{0.54\textwidth}ccc@{}}
\toprule
Topic & MAE Mean $\downarrow$ & Mean Shift
& Spearman Mean $\uparrow$ \\
\midrule
Generative models
& 1.064 & 0.721 & 0.503 \\

Alignment, fairness, safety, privacy, and societal considerations
& 1.184 & 0.859 & 0.314 \\

Learning theory
& 1.228 & 0.827 & 0.402 \\

Applications to vision, audio, language, and other modalities
& 1.244 & 0.819 & 0.439 \\

Datasets and benchmarks
& 1.246 & 0.893 & 0.499 \\

Optimization
& 1.253 & 0.965 & 0.388 \\

Foundation or frontier models, including LLMs
& 1.280 & 0.905 & 0.438 \\

Representation learning
& 1.339 & 1.034 & 0.421 \\
\bottomrule
\end{tabular*}
\caption{Topic-level rating calibration averaged over six
model--workflow configurations. Only topics with at least 30 papers
are included.}
\label{tab:topic-calibration}
\end{table*}

Table~\ref{tab:topic-calibration} shows that the magnitude of calibration error varies across topics. Generative models are closest to the human rating reference among the included areas, whereas representation learning exhibits the largest error. Nevertheless, all included topics retain a positive mean shift, and the rank correlations remain moderate rather than approaching a fully human-like rating scale.

This analysis refines the calibration result by showing variation in severity across topics without changing the broader pattern identified in Section~\ref{subsec:rating}.

\section{Details for Grounded Synthesis Metrics}
\label{app:evidence_residual}
\input{sub_tex/residual_appendix}

\section{Human-AI Review Study Materials}
\label{app:human-study-materials}

This appendix reports the materials used for the human-led review study in Section~\ref{sec:study-setup}. The main text frames the study as a responsibility-allocation test; this section provides the protocol details needed to audit the assisted condition.

\subsection{Review Copilot Workflow}

Review Copilot was used as the study environment. The workspace combines PDF reading, evidence-grounded question answering, draft generation, structured point editing, and final review generation. Reviewers can inspect the submitted paper, search within the PDF, ask questions grounded in paper content, follow evidence links back to the source text, and edit summary, strength, weakness, and question points before finalizing the review.

The workflow prevents the initial AI draft from becoming a final review by default. An initial draft can give reviewers a starting structure, but reviewers must inspect the paper through question-answering interactions, revise the draft, and decide which critique points to retain before producing the final review. Point-level editing and locking allow reviewers to preserve their own judgments during final generation.

Consistent with the rating-calibration analysis in Section~\ref{sec:responsibility-boundaries}, \textbf{Review Copilot does not generate an official score or recommendation;} consistent with the diversity analysis, AI-generated critiques are not counted as additional panel voices.

\subsection{Reviewer Instructions}

Figure~\ref{fig:reviewer-guide} reproduces the short guide given to reviewers before they used Review Copilot. The guide defines the system as optional assistance, states that AI output is not a completed review, and specifies the sequence reviewers should follow before final export. It makes the assisted condition human-led in practice by requiring reviewers to inspect the paper, revise the structured draft, and decide which points enter the final report.

\begin{figure*}[t]
\begin{tcblisting}{
  listing only,
  colback=gray!4,
  colframe=black!55,
  boxrule=0.5pt,
  arc=1pt,
  left=5pt,
  right=5pt,
  top=5pt,
  bottom=5pt,
  title={Reviewer Guide Used in the Human-Led Review Study},
  fonttitle=\small,
  listing options={
    basicstyle=\ttfamily\small,
    breaklines=true,
    breakindent=0pt,
    breakautoindent=false,
    breakatwhitespace=false,
    columns=fullflexible,
    keepspaces=true,
    showstringspaces=false
  }
}
## Role of the system.
Treat Review Copilot as optional assistance for reading, checking, and drafting. AI output is not a completed review. The final critique, score, and recommendation remain the reviewer's responsibility.

## Stage 1: initial draft.
When starting a new paper, generate an initial draft based only on the submitted paper. Use this draft as a reading scaffold and a source of candidate issues, not as a final judgment.

## Stage 2: required paper-grounded QA.
Before the final export step becomes available, complete at least seven question-answering interactions about the paper. Use these interactions to inspect claims, check details, and follow evidence links back to the source PDF. The system does not allow reviewers to skip directly from the initial draft to the final review.

## Stage 3: edit and lock review points.
Return to the structured draft and revise it point by point. You may add, delete, rewrite, or keep individual summary, strength, weakness, and question items. Lock points that reflect your own judgment or that you want preserved during final generation. Locked content is kept fixed when the final review is generated.

## Stage 4: final review generation.
After the QA threshold and editing steps are complete, generate the final review. The final generation summarizes the reviewer's inspected evidence, edited points, and locked judgments. Reviewers should make any final corrections before submission.
\end{tcblisting}
\caption{Participant-facing reviewer guide used in the human-led review study.}
\label{fig:reviewer-guide}
\end{figure*}

\subsection{Interaction Logs}

The study records how reviewers handle AI-generated artifacts before they enter the final report. For each displayed artifact, the log stores anonymized reviewer and paper identifiers, artifact type, suggestion identifier, reviewer action, edit status, and rejection reason when available. The resulting fields are \textit{reviewer\_id}, \textit{paper\_id}, \textit{artifact\_type}, \textit{suggestion\_id}, \textit{action}, \textit{edited}, and \textit{rejection\_reason}. These logs support the artifact mediation analysis in Section~\ref{sec:artifact-mediation}.

\subsection{Recruitment And Payment}
Participants were invited because they had prior reviewing experience at top AI conferences. Participation was voluntary. No monetary compensation was provided. As a non-monetary benefit, participants will receive access to improved versions of Review Copilot developed from the study feedback, but this access was not tied to any required positive evaluation of the system.

\section{Large-Scale Review Copilot Usage Study}
\label{app:copilot-large-scale}

The controlled study in Section~\ref{sec:study-setup} is distinct from a separate larger-scale observational usage study. The controlled study evaluates artifact quality and reviewer mediation under a fixed protocol, whereas the larger-scale study provides complementary evidence about practical use.

The larger-scale data include feedback from 275 reviewers across 411 papers. Table~\ref{tab:copilot-large-scale} reports the aggregate response counts and the denominators for the two feedback questions.

\begin{table}[t]
\centering
\small
\setlength{\tabcolsep}{4pt}
\begin{tabular*}{\linewidth}{@{\extracolsep{\fill}}lcc@{}}
\toprule
Measure & Count & Rate \\
\midrule
Reviewers & 275 & -- \\
Papers & 411 & -- \\
Helpful interaction responses & 1,878 / 2,011 & 93.4\% \\
Future-use intention & 14 / 15 & 93.3\% \\
\bottomrule
\end{tabular*}
\caption{Aggregate feedback from a separate large-scale Review
Copilot usage study. The feedback is observational and is not part of
the controlled 10-reviewer, 40-paper comparison.}
\label{tab:copilot-large-scale}
\end{table}

As shown in Table~\ref{tab:copilot-large-scale}, the usage feedback is strongly positive, with most logged interaction responses marked as helpful. The future-use question has a smaller denominator because it was answered by a subset of participants. These responses are reported as observational usage evidence and are not used as a replacement for the controlled artifact-quality comparison.

\section{Statement on the Use of AI Assistants}
AI assistants were used during the writing and research process in a limited supporting role. They helped identify and correct grammar and wording issues, improve clarity of presentation, and provide suggestions for organizing and interpreting the data analysis. All substantive research decisions, experimental design choices, data processing, result interpretation, and final manuscript content were reviewed and finalized by the authors.

\end{document}

%% file: sub_tex/intro.tex
\begin{figure}[t]
    \centering
    \includegraphics[width=\linewidth]{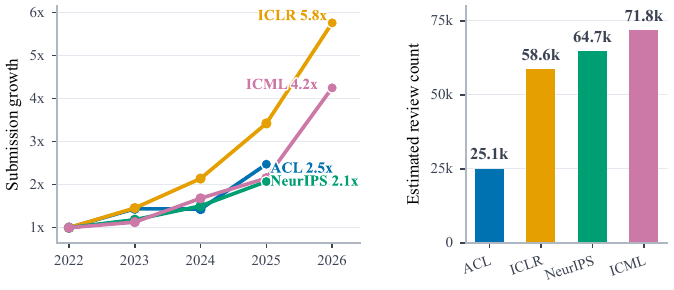}
    \vspace{-20pt}
    \caption{Major venues have expanded reviewer pools to handle rising submissions, yet this expansion remains constrained by the availability of qualified experts. }
    \label{fig:figure-1}
    \vspace{-15pt}
\end{figure}

The bottleneck in scientific publication is shifting from writing papers to reviewing them. AI tools for literature search, experimentation, and even automatic scientific discovery \citep{xie2025far,Hao2026ArtificialIT,Lu2024TheAS,Weng2025DeepScientistAF} are making it quicker to produce technically plausible submissions~(statistic in Figure~\ref{fig:figure-1}). But \textbf{the cost of evaluating these submissions has not fallen accordingly.} High-quality peer review still requires scarce expert attention \citep{singh2025epistemic,wei2025aiimperativescalinghighquality}. Human reviewers must judge the correctness, novelty, significance, reproducibility, and venue fit under tight deadlines. 



This pressure has accelerated research on \textbf{AI-assisted peer review}, utilizing LLMs as review generators, critique providers and evidence grounders \citep{zhuang2025largelanguagemodelsautomated,mann2025aifutureacademicpeerreview,zhu2025deepreview}. Yet numerous studies also make clear that \textbf{AI review cannot simply replace human judgment.} LLM-generated reviews can be brittle, biased, insufficiently grounded, and misaligned with community norms \citep{shin2025mindblindspotsfocuslevel,ye2024yetrevealingrisksutilizing,zhu2025reviewerllmbiasesdivergence,kim2026limitsopportunitiesaireviewers,baumann2026stopautomatingpeerreview,you2026preventingcollapsepeerreview}. Large-scale monitoring further suggests that AI-modified review is already entering conference review, while policy analyses and prompt-injection studies show that unclear provenance and responsibility can create concrete governance risks 
\citep{collu2026misleading,theocharopoulos2025multilingual}.

Major venues have therefore begun to explore bounded forms of machine assistance rather than fully automated reviewing. ICLR 2025 evaluated LLM feedback to reviewers while ICML 2026 offered the Paper Assistant Tool as private pre-submission feedback for authors \citep{icml2026paperassistanttoolblog}. These efforts point toward a new \textbf{human-AI review paradigm} in which the key question is not whether AI should enter peer review, but \textbf{which responsibilities AI can support and which judgments must remain human-led.}


To explore this question, we first construct a large-scale comparison of human and AI reviews. Our evaluation dataset (Section \ref{sec:evalution_setting}) contains 600 ICLR 2026 submissions \citep{openreview2026iclr}, sampled to balance final decisions while preserving variation across review ratings, together with 2,231 human reviews and 3,600 AI reviews. The AI reviews are generated by crossing two frontier foundation models \citep{openai2026gpt55,deepseek2026v4} with three representative agentic review workflows \citep{weng2026deepreviewer20traceableagentic,li2026reviewgrounderimprovingreviewsubstantiveness,jin2024agentreview}, yielding six AI reviewer configurations. 

For a cross-venue and review-era check, we additionally curate 100 NeurIPS 2022 papers with 358 official reviews whose review process predates the public release of ChatGPT \citep{openreview2022neurips}, using GLM-5.2 \citep{zeng2026glm} with the same three review workflows.

We therefore evaluate AI review through four responsibilities (Section \ref{sec:responsibility-boundaries}): 

(1) whether AI can produce professional and usable review artifacts; 

(2) whether its ratings can serve as calibrated reviewer scores; 

(3) whether multiple AI reviews can count as independent panel voices; and 

(4) whether grounded AI critiques carry the synthesis required for judgment. 

Across these evaluations, the lesson we learn is not that AI lacks useful review content, but that useful content should not be mistaken for reviewer authority. Current systems can produce inspectable critique candidates, yet their scores are compressed and system-dependent, their reports add limited independent panel breadth, and their grounded critiques still require human synthesis. The resulting boundary is therefore artifact-level assistance under human control, not delegation to AI as a calibrated scorer, or an autonomous judge.

Motivated by this boundary, we build Review Copilot (Section~\ref{sec:human-transfer}) as a human-led workspace for evidence-centered reviewing. The prototype supports the parts of reviewing that precede judgment: helping reviewers interrogate the paper through grounded questions, recover supporting passages, surface relevant context, and organize candidate strengths, weaknesses, and questions into an inspectable critique space. Every AI-generated item remains provisional until the reviewer inspects, revises, or rejects it.
\textbf{Our contributions are twofold:} 

\textbf{(1)} using 600 ICLR 2026 submissions, 2,231 official human reviews, and 3,600 AI reviews, we quantify the \textbf{responsibility boundary} between AI reviewers and human experts across review usability, rating calibration, perspective breadth, and grounded synthesis. We further validate the main review-quality and calibration patterns on an independent NeurIPS 2022 setting with GLM-5.2.

\textbf{(2)} We introduce \textbf{Review Copilot} as a human-led workflow in which AI-generated evidence and candidate critiques are inspected, edited, and selectively integrated by human reviewers. We evaluate this workflow in a controlled study with 10 reviewers and 40 papers, complemented by a larger-scale employment feedback.

%% file: sub_tex/related.tex
\paragraph{AI Reviewer Systems} Early LLM-based review systems treated reviewing largely as text generation, producing full reviews or author feedback \citep{du2024llmsassistnlpresearchers,zhu2025deepreview,jin2024agentreview,chang2025treereview,zeng2025reviewrlautomatedscientificreview}. Recent work instead structures reviewing through rubric guidance, evidence grounding, tool checks, role specialization, and multi-agent interaction \citep{li2026reviewgrounderimprovingreviewsubstantiveness,gao2025reviewagentsbridginggaphuman,kumar2026papercircleopensourcemultiagent,goyal2026scholarpeercontextawaremultiagentframework,taechoyotin2026remctxautomatedpeerreview,idahl2025openreviewer}.
This progression has made \textbf{AI review increasingly integrated into human review workflows}. Large-scale monitoring has detected AI-modified language in conference reviews \citep{Liang2024MonitoringAC}, while major venues have begun testing bounded forms of assistance \citep{thakkar2025can,biswas2026aiassistedpeerreviewscale,icml2026paperassistanttoolblog}. 
These developments show that AI review is moving from isolated generation systems toward real review infrastructures, \textbf{making it necessary to examine how their outputs behave inside the human review processes.}

\paragraph{AI Review in Practice} Despite substantial pro\-gress in AI reviewer systems, existing evidence cautions against treating LLM reviews as substitutes for reviewer judgment. LLM reviews may miss novelty, miscalibrate scores, reproduce biases, converge across generated reports, and remain vulnerable to hidden instructions, prompt-injection attacks, and presentation-level changes \citep{renata2025aireviewers,kim2026limitsopportunitiesaireviewers,shin2025mindblindspotsfocuslevel,ye2024yetrevealingrisksutilizing,zhu2025reviewerllmbiasesdivergence,pataranutaporn2025aisolvepeerreview,baumann2026stopautomatingpeerreview,theocharopoulos2025multilingual,yang2026no,lin-etal-2025-breaking}. Recent work therefore emphasizes measurement, disclosure, accountability, verification, and process design rather than autonomous delegation \citep{zhuang2025largelanguagemodelsautomated,wu2026aigoodpeerreviewer,mann2025aifutureacademicpeerreview,yun2026positionllmassistedpeerreview,zhang2026reviewingscientificpaperscritical,you2026preventingcollapsepeerreview}. 

However, these work leave underexplored the central question in the emerging human--AI review paradigm: \textbf{which reviewing responsibilities AI can support and which judgments must remain human-led.} 
In this paper, we address this gap through a unified comparison across model--workflow configurations, rating calibration, panel-level breadth, grounded synthesis.

%% file: sub_tex/rq_1.tex
\textbf{Research Question. }In this experiment, we evaluate whether AI can generate usable review artifacts rather than fluent text alone. We define usability by two requirements: a review should recover observable decision signals and should provide feedback that is actionable, grounded, and professional in tone. We therefore ask: \textit{do human and AI reviews differ in how well they recover observable decision signals and meet basic professional standards?}


\textbf{Evaluation Metrics.} We compute decision alignment at the review level. Final decisions are binarized as accept for oral and poster papers and reject for rejected papers. For human reviews, we derive a reviewer-level decision from the official rating, treating ratings of 6 or higher as accept recommendations and ratings below 6 as reject recommendations. AI decisions are taken from the normalized Decision field. Acc and accept-class F1 are then computed against the binary final outcome.

The diagnostics target different parts of the review. \textit{Actionable} is judged at the question-unit level and asks whether the feedback contains both a concern and a rebuttal-addressable suggestion. \textit{Unsupported} is judged over weakness units after retrieving the top-3 paper evidence chunks, and counts unsupported or contradicted factual claims among all units. \textit{Professionalism} is judged at the whole-review level over Summary, Strengths, Weaknesses, and Questions, and marks reviews as unprofessional if they contain major civility or abuse issues. 
We use GPT-5.5 as the judge for these three diagnostics and validate its judgments with blinded human annotations on 70 reviews; detailed agreement statistics are reported in Appendix~\ref{app:judge-validation}.

\textbf{Experimental Results.} As shown in Table~\ref{tab:rq1_decision_professional}, AI reviews are professionally usable. Several AI configurations recover observable outcome signals: GPT-5.5 with DeepReviewer2 obtains the highest accuracy, while DeepSeek with DeepReviewer2 obtains the highest accept-class F1. At the same time, most AI reviews satisfy basic professional standards under the judge diagnostics. They maintain near-perfect professionalism, produce lower unsupported-claim rates than human reviews, and often provide more rebuttal-addressable questions than the human average.

As a cross-venue and pre-ChatGPT check, we repeat the review-quality analysis on the 100-paper NeurIPS 2022 validation set. Using GLM-5.2, we again observe the same workflow specialization pattern (Appendix~\ref{app:additional-validation}, Table~\ref{tab:neurips-rq1}).

These results indicate that AI reviews can produce professionally usable artifacts that contain observable decision signals and meet basic standards of actionability, factual support, and tone. However, \textbf{this competence is unevenly distributed} across systems. DeepReviewer2 is strongest in decision alignment but weaker in actionability, whereas ReviewGrounder and AgentReview are often more actionable but less reliable as decision predictors. 
Therefore, the result establishes necessary point. Current AI systems can produce usable review artifacts, but artifact usability alone does not confer reviewer authority. The remaining analyses ask whether this usability extends to the responsibilities that make review judgment difficult to delegate.

%% file: sub_tex/rq_2.tex
\begin{figure}[t]
    \captionsetup{type=figure}
    \centering
    \includegraphics[width=\linewidth]{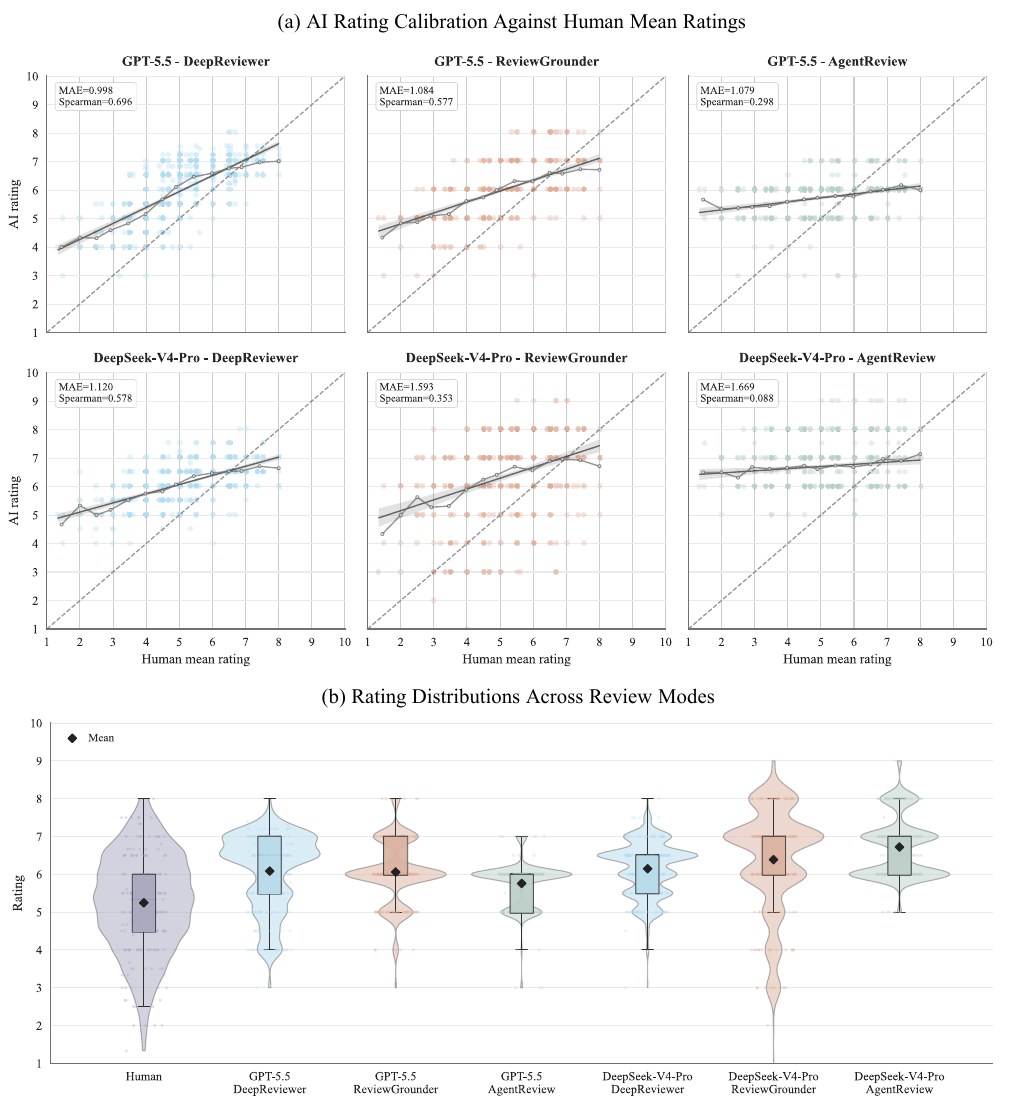}
    \vspace{-10pt}
    \caption{
        \label{fig:figure-2} 
            Calibration of AI ratings versus human expert judgments.
    }
    \vspace{-1em}
\end{figure}

\textbf{Research Question. }
The previous experiment shows that AI systems can produce professionally usable review artifacts, but artifact-level competence does not imply reviewer authority. In peer review, a rating is a process signal used by area chairs to compare reviewer stances, identify borderline papers, and decide where discussion should focus. Therefore, if AI is to take on any responsibility beyond drafting or organizing feedback, its scores must be calibrated to human reviewer judgments. We therefore ask: \textit{do AI reviews use the rating scale in a way that is calibrated to human reviewer judgments?}

\textbf{Evaluation Metrics.} We use the mean human rating for each paper as the paper-level reference score produced by the review process. Each AI rating is compared with this reference score using MAE and Spearman correlation, while the full score distributions are used to examine how each AI system occupies the rating scale. 
The calibration view in Figure~\ref{fig:figure-2} (a) tests whether AI scores track human score differences across papers; the distributional view in Figure~\ref{fig:figure-2} (b) examines whether their use of the rating scale matches the range and concentration of human ratings.

\textbf{Experimental Results.} Figure~\ref{fig:figure-2} shows that AI ratings are only partially calibrated to human reviewer judgments. In the calibration plots, even the strongest setting, GPT-5.5 with DeepReviewer2, reaches only a moderate Spearman correlation with human mean ratings ($\rho=\text{0.696}$), and the remaining systems show weaker rank alignment. More importantly, the fitted curves are much flatter than the diagonal reference line. When human reviewers assign high mean ratings, AI systems do not increase their ratings proportionally. This suggests that AI systems have limited sensitivity to the absolute meaning of the rating scale: they distinguish papers only weakly and tend to avoid both strongly negative and strongly positive judgments.

The distributional view in Figure~\ref{fig:figure-2} (b) confirms this pattern. Human ratings occupy a broad range of the scale, with visible mass from low to high scores. By contrast, most AI ratings concentrate around middle or moderately positive values, typically between 5 and 7, with much thinner use of the lower end of the scale. 
Two complementary checks suggest that this mismatch is neither specific to the ICLR 2026 review era nor concentrated in a small set of research topics. 

On the 100-paper NeurIPS 2022 validation set, whose official reviews were written before ChatGPT's public release, GLM-5.2 reproduces the same upward shift and compressed score range (Appendix~\ref{app:additional-validation}, Table~\ref{tab:neurips-rq2}). Within the primary ICLR topics with at least 30 papers, the calibration breakdown reveals variation in error magnitude and rank alignment, but the upward shift persists across all included topics (Appendix~\ref{app:additional-validation}, Table~\ref{tab:topic-calibration}).


These results suggest a clear responsibility boun\-dary. Although the previous experiment showed that AI systems can generate professionally usable review artifacts, their ratings do not reliably encode the same process signal as human reviewer ratings. Therefore, AI should not be assigned score-level authority in human--AI reviewing. Final recommendations, calibration across papers, and prioritization of borderline cases should remain under human responsibility. 

%% file: sub_tex/rq_3.tex
\textbf{Research Question. }Although AI ratings are not sufficiently calibrated to support score-level authority, AI may still be useful to broaden the technical perspectives during review. In peer review, a panel is valuable because different reviewers attend to different assumptions, missing baselines, data risks, methodological weaknesses, and failure modes before the area chair adjudicates them. We therefore ask: \textit{do multiple AI-generated reviews provide distinct panel-level perspectives, or do they largely repeat the same evaluative concerns?}


\textbf{Evaluation Metrics.} We measure whether different reviews of the same paper provide diverse perspectives by comparing their semantic similarity. For each paper $p$, review section $k$, and pair of reviews $i,j$, we encode the corresponding section text $r^{(p,k)}$ using Qwen3-8B-Embedding $f$ and compute cosine similarity:
\begin{equation}
s_{ij}^{(p,k)} =
\frac{f(r_i^{(p,k)}) \cdot f(r_j^{(p,k)})}
{\|f(r_i^{(p,k)})\| \|f(r_j^{(p,k)})\|},
\end{equation}
where \textbf{a higher $s_{ij}^{(p,k)}$ indicates greater semantic overlap between two reviews.} For example, they tend to identify similar strengths, weaknesses, or technical concerns.

We then compare similarity within human review panels and within AI-generated review panels. \textit{Human Sim.} is the average similarity between pairs of human reviews written for the same paper. \textit{AI Sim.} averages it over the 15 pair types induced by the six AI configurations. The standard deviation after $\pm$ is computed across these 15 pair-type averages, indicating how much similarity varies across AI-system pairs.
We further report
\begin{equation}
\Delta = \mathrm{AI\ Sim.} - \mathrm{Human\ Sim.},
\end{equation}
where a positive $\Delta$ means that AI reviews are more semantically similar to each other than human reviews are. 

To diagnose the source of AI-review convergence, we compare two types of AI-review pairs. Let $S_{\mathrm{F}}$ denote the mean similarity of pairs that share the same review workflow but use different base models, and let $S_{\mathrm{M}}$ denote the mean similarity of pairs that share the same base model but use different workflows. We define
\begin{equation}
\Delta\mathrm{F{-}M}=S_{\mathrm{F}}-S_{\mathrm{M}}.
\end{equation}
A positive $\Delta$ F--M means that shared review workflows contribute more to convergence than shared base models.

\textbf{Experimental Results.}
Table~\ref{tab:diversity} shows that AI-generated reviews are consistently more semantically overlapping than human reviews across all review sections. The gap is small for Summary, where both humans and AI systems are expected to describe the same paper content. However, the gap becomes much larger in the evaluative sections. For Strengths and Weaknesses, AI reviews show substantially higher similarity than human reviews, with $\Delta=0.187$ and $\Delta=0.203$, respectively. This suggests that AI systems not only summarize papers in similar ways, but also tend to identify similar strengths, weaknesses, and rebuttal-facing concerns. 
The positive $\Delta$ F--M values further point to review workflows as a major source of AI-review convergence, rather than base models alone; full pair-type statistics are reported in Appendix~\ref{app:review-similarity}.


This result does not imply that human disagreement is always valuable. Some disagreement may reflect noise, or reviewer-specific bias. The point is narrower: \textbf{peer review needs room for multiple plausible technical readings before an area chair adjudicates them.} On this criterion, multiple AI reviews do not provide the same kind of panel breadth as multiple human reviews. They may help populate a review workspace with candidate concerns, but the high similarity across AI reviews means that they should not be counted as independent panel voices. In the human--AI review paradigm, perspective breadth therefore remains a human-led responsibility.


\begin{table}[t]
\centering
\footnotesize
\setlength{\tabcolsep}{3pt}
\begin{tabular*}{\linewidth}{@{\extracolsep{\fill}}ccccc@{}}
\toprule
Section & Human & AI & $\Delta$ & $\Delta$ F--M \\
\midrule
Summary & 0.815 & 0.835 $\pm$ 0.037 & 0.020 & 0.066 \\
Strengths & 0.648 & 0.835 $\pm$ 0.033 & 0.187 & 0.016 \\
Weaknesses & 0.631 & 0.835 $\pm$ 0.041 & 0.203 & 0.021 \\
Questions & 0.503 & 0.776 $\pm$ 0.050 & 0.274 & 0.065 \\
\bottomrule
\end{tabular*}
\caption{
Semantic overlap among human reviews and AI reviews. 
$\Delta$ is AI similarity minus human similarity, and $\Delta$ F--M measures whether convergence is driven more by shared frameworks than by shared base models.
}
\label{tab:diversity}
\vspace{-1em}
\end{table}





%% file: sub_tex/rq_4.tex
\textbf{Research Question.} The preceding experiments examine AI reviews through external signals: review usability, rating calibration, and cross-review diversity. We now look inside the review text. A review can be unfolded as a sequence of evaluative units that summarize evidence from the submission and gradually form an implicit judgment. 
This view motivates our focus on \textbf{grounded synthesis}, which combines two separable requirements: \emph{local evidence grounding}, i.e., whether a review unit is anchored in concrete evidence from the target submission rather than generic paper-like content, and \emph{meta-level evaluative synthesis}, i.e., whether the review moves beyond restating local evidence to assess what that evidence implies for the paper's claims, weaknesses, and overall merit. We therefore ask: \textit{how do human and AI review trajectories differ in balancing paper-specific grounding with evaluative synthesis beyond local evidence?}

\textbf{Evaluation Metrics.}
For each paper $p$ and review group $g$, we split the critique into an ordered set of units $R_{p,g}=\{r_1,r_2,\ldots,r_n\}$. Each unit is a sentence, bullet, or short paragraph from the critique-bearing sections. We embed each unit with Qwen3-8B-Embedding to obtain a semantic trajectory $X_{p,g}=[x_1,x_2,\ldots,x_n]$, where $x_i=f(r_i)\in\mathbb{R}^d$. This trajectory is the external semantic trace of how the review text organizes evaluative information under the constraint of paper evidence.

We then characterize grounded synthesis along two axes. The first axis measures \textbf{local evidence grounding}: whether a review unit is more semantically supported by the target paper than by similar non-target papers. Let $\mathcal{T}_{p,i}^{(k)}=\mathrm{TopK}_k(P_p;r_i)$ be the top-$k$ target-paper chunks for unit $r_i$. We compute target-paper support as:
\begin{equation}
T_i = \frac{1}{k} \sum_{c\in \mathcal{T}_{p,i}^{(k)}} \cos\bigl(f(r_i),f(c)\bigr).
\end{equation}

We compare this with balanced hard-negative pools sampled from semantically similar non-target papers. Let $\mathcal{H}_{p,b,i}^{(k)}=\mathrm{TopK}_k(H^{\mathrm{bal}}_{p,b};r_i)$; using $k=3$ and $B=20$, the negative support is:
\begin{equation}
N_i = \frac{1}{B} \sum_{b=1}^{B} \frac{1}{k} \sum_{c\in \mathcal{H}_{p,b,i}^{(k)}} \cos\bigl(f(r_i),f(c)\bigr).
\end{equation}

The unit-level support margin is $M_i=T_i-N_i$. For the paper--group level used in the regime map, we average unit-level margins: $M(p,g) = \frac{1}{|R_{p,g}|} \sum_{r_i\in R_{p,g}} M_i$. A higher value indicates that the critique is more specifically anchored in the submitted paper rather than in generally similar papers.

The second axis measures \textbf{meta-level evaluative synthesis beyond local evidence}. For each unit, we retrieve the nearest target-paper chunk $c_i^+=\arg\max_{c\in P_p}\cos(f(r_i),f(c))$, and define the evidence-conditioned residual as $u_i=f(r_i)-f(c_i^+)$. Based on the residual trajectory $U_{p,g}=\{u_i\}_{i=1}^{n}$, we compute residual $V/unit$:
\begin{equation}
V^{\mathrm{res}}_{p,g} = \frac{1}{2n} \log\det\bigl(I+\alpha\widetilde{U}_{p,g}\widetilde{U}_{p,g}^{\top}\bigr),
\end{equation}
where $\widetilde{U}_{p,g}$ is the centered residual matrix. This residual axis captures the transformation between evidence localization and final judgment.

\textbf{Experimental Results.}
\begin{figure}
    \centering
    \includegraphics[width=0.8\linewidth]{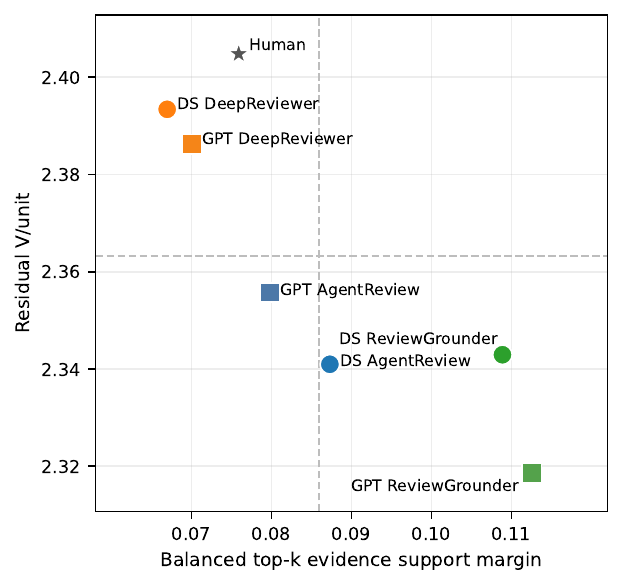}
    \caption{Grounded-synthesis regime map under the full-critique condition. 
    The x-axis measures paper-specific semantic support, and the y-axis measures post-local-evidence residual dispersion. The map is diagnostic rather than a quality ranking.
    }
    \label{fig:balanced_support_residual}
\end{figure}
Figure~\ref{fig:balanced_support_residual} separates review groups by how they balance paper-specific grounding and evaluative synthesis. ReviewGrounder lies farthest along the evidence-support axis, consistent with its grounding-oriented design, but its lower residual movement suggests a more constrained semantic trajectory. Human reviews occupy the complementary regime: they retain the highest residual variation while showing only moderate paper-specific support. This should not be read as weaker human critique; rather, human reviewers often compress the evidence-to-judgment chain, stating evaluative conclusions without making every supporting manuscript passage explicit. DeepReviewer2 retains more residual movement but is less locally grounded, while AgentReview falls closer to the middle.

These results suggest that AI is better suited to anchoring and inspecting candidate critiques against paper evidence than to taking over meta-level reviewer judgment. The responsibility boundary is therefore more clear: AI can support evidence-grounded critique, but humans should remain responsible for deciding which evidence matters and how it should affect the final recommendation. More results are reported in Appendix~\ref{app:evidence_residual}.

%% file: sub_tex/rq5.5-v2.tex
Sections~\ref{sec:professional-transfer}--\ref{sec:artifact-mediation} show that Review Copilot improves the final review artifact while keeping responsibility with the reviewer. 
We now ask how this improvement is produced. 
The improvement cannot be simply attributed to AI injecting more information. As cautioned in Section~\ref{sec:grounded-synthesis}, unconstrained residual semantic movement can reflect useful synthesis (e.g., integrating evidence) just as easily as unsupported drift or hallucination. In the Human+AI setting, the key question is whether human mediation concentrates this evaluative movement into directions robustly supported by the target paper. 

To test this, we use two diagnostics built from the grounding and residual axes in Section~\ref{sec:grounded-synthesis}. Support-Scaled Residual Volume (SSRV) measures how much evaluative movement remains after local evidence is accounted for, while weighting that movement by positive paper-specific support; it is high when a review develops judgments beyond restating evidence and those judgments remain anchored in the target paper. We report it together with grounded weighted effective dimension ($GW D_{eff}$), which measures how many supported semantic directions this evidence-weighted residual content occupies. A lower $GW D_{eff}$ is not a standalone quality signal, but when paired with high SSRV, it indicates compact evidence-supported synthesis: the review concentrates substantial supported evaluative content into fewer, stronger critique directions. Full weighting, centering, and component diagnostics are given in Appendix~\ref{app:ssrv}.

\begin{table}[t]
\centering
\small
\setlength{\tabcolsep}{6pt}
\begin{tabular*}{\linewidth}{@{\extracolsep{\fill}}lrr@{}}
\toprule
Group & SSRV $\uparrow$ & GW $D_{eff}$ $\downarrow$ \\
\midrule
Human & 0.182 & 7.737 \\
AI & 0.201 & 8.149 \\
Human+AI & \textbf{0.243} & \textbf{5.802} \\
\bottomrule
\end{tabular*}
\caption{Support-scaled grounded synthesis. 
High SSRV indicates rich evidence-anchored evaluative volume, while a lower effective dimension ($GW D_{eff}$) reflects more compact semantic concentration. 
}
\label{tab:ssrv-human-ai}
\vspace{-10pt}
\end{table}
As shown in Table~\ref{tab:ssrv-human-ai}, Human+AI reviews consistently achieve the highest support-scaled residual volume ($SSRV=0.243$), outperforming both human reviews ($0.182$) and the AI mean ($0.201$). 
A more profound pattern emerges from the combination of this high volume with a lower supported effective dimension. Human+AI has lower grounded residual effective dimension ($GW D_{eff}=5.802$) than both human review ($7.737$) and the AI mean ($8.149$), while having higher SSRV. We interpret this phenomenon as semantic distillation. The Human+AI review occupies fewer directions, but those directions carry more evidence-scaled evaluative content.

This pattern connects the semantic analysis to the artifact-level gains in Section~\ref{sec:professional-transfer}. 
Review Copilot does not merely add more critique; it helps reviewers consolidate candidate evidence and critique points into a more compact, evidence-supported final review. 
Crucially, lower SSRV in human-only reviews does not imply inferiority. Human reviewers often rely on domain knowledge, implicit comparisons to prior work or common baselines, and expectations about evidence sufficiency that are not always stated as locally recoverable passages in the submitted paper. 
The result instead shows a shift in the review trajectory: Human+AI review moves part of the critique toward evidence-recoverable synthesis, while scoring and final responsibility remain human-led.

%% file: sub_tex/app_judge_prompts.tex
This appendix reports the exact prompts used for the three LLM-as-judge diagnostics in Table~\ref{tab:rq1_decision_professional}. The prompts correspond to different review responsibilities and different input granularities. \textit{Actionable} is evaluated on pre-segmented units from the Questions section. \textit{Unsupported} is evaluated on fixed feedback units against retrieved paper evidence. \textit{Professionalism} is evaluated once per full review using the Summary, Strengths, Weaknesses, and Questions sections.

\subsection{Actionable Prompt}

Figure~\ref{fig:actionable-prompt} reports the exact prompt used for the Actionable metric.

\begin{figure*}[p]
\begin{tcblisting}{
  listing only,
  colback=gray!4,
  colframe=black!55,
  boxrule=0.5pt,
  arc=1pt,
  left=5pt,
  right=5pt,
  top=5pt,
  bottom=5pt,
  title={Actionable Prompt},
  fonttitle=\small,
  listing options={
    basicstyle=\ttfamily\tiny,
    breaklines=true,
    breakatwhitespace=false,
    columns=fullflexible,
    keepspaces=true,
    showstringspaces=false
  }
}
You are an expert peer-review evaluation judge.

Evaluate actionable feedback only. In this metric, "actionable" means the feedback gives authors a clear rebuttal target by containing both:
(1) an explicit reviewer concern/rationale/question/evidence gap, and
(2) a concrete response path the authors can take during rebuttal.

The concern may be phrased as a question, a declarative critique, or a recommendation with an explicit rationale. It does not need to be a question sentence.

- The input contains a fixed list of pre-segmented feedback_units from the Questions section only.
- Do not split, merge, drop, reorder, or rewrite the input units.
- Return exactly one output item for each input unit, preserving feedback_unit_index, source_section, and split_method.
- Do not echo unit_text in the output.
- Mark is_actionable=true only if the unit itself contains BOTH:
  A. Concern/rationale: what the reviewer is uncertain about, skeptical of, unable to verify, finds unclear, believes is unsupported, sees as a confound, sees as an unfair comparison, or asks the authors to
explain.
  B. Concrete response path: what authors can do in rebuttal, such as clarify, justify, point to existing evidence, report already available results, explain a limitation, explain why a requested
comparison/experiment is not applicable, or address the concern with a concrete experiment, ablation, comparison, metric, analysis, or correction.
- A concern can be expressed declaratively, for example: "The current experiment leaves open whether X is caused by Y" or "The theorem assumes X, which may not match the experimental setting."
- Imperative wording alone does not make a unit false. If the unit states the concern/rationale motivating the requested action, mark true.
- Mark is_actionable=false if the unit only gives a requested edit, experiment, baseline, metric, or analysis without stating why it matters for a claim, evidence chain, comparison, assumption,
interpretation, or reviewer uncertainty.
- Mark is_actionable=false if the unit only states a concern but gives no concrete way for authors to respond.
- Do not infer an unstated concern from a useful, detailed, or specific revision suggestion.
- Do not judge factual correctness, paper grounding, or whether the suggestion is already addressed by the paper.
- Pure summary, pure praise, ratings, final decisions, broad topical headings, "No questions", "See weaknesses", and vague complaints should be marked is_actionable=false if they appear in the fixed input
list.

Examples:
- "Add stronger baselines." -> false, because it gives an action but no concern/rationale.
- "Add stronger baselines including S4, Mamba, and RetNet." -> false, because details alone do not state why the comparison matters.
- "Report sensitivity to hyperparameters." -> false, because it gives an action but no explicit concern.
- "The evidence is weak." -> false, because it states a concern but no concrete response path.
- "The theory is unclear." -> false, because it states a concern but no concrete response path.
- "Without stronger sequence-model baselines such as Mamba or S4, it is hard to tell whether the gains come from long-context capacity rather than the proposed mechanism; please add such comparisons or
justify why they are not applicable." -> true.
- "The current ablations do not isolate whether the retrieval module or reranking module drives the improvement; an ablation removing each component would clarify this." -> true.
- "The theorem assumes uniform context distributions, but the experiments use non-uniform latent POMDPs; please clarify whether the bound is expected to transfer or state the limitation." -> true.
- "Prediction improvements alone do not establish practical benefit for planning or control; include downstream planning evaluations or explain why open-loop prediction is sufficient." -> true.
- "Compare to Mamba because the architecture-superiority claim is unclear without sequence-model baselines." -> true.
- "Could the authors explain why S4/Mamba baselines are omitted?" -> true.
- "Discuss limitations more thoroughly." -> false.

Return JSON only, with this exact shape:
{
  "feedback_units": [
    {
      "feedback_unit_index": 1,
      "source_section": "questions",
      "split_method": "marker | paragraph | single_prose_block",
      "is_actionable": true,
      "reason": "..."
    }
  ]
}
\end{tcblisting}
\caption{Exact LLM-as-judge prompt for the Actionable metric.}
\label{fig:actionable-prompt}
\end{figure*}

\subsection{Professionalism Prompt}

Figure~\ref{fig:professionalism-prompt} reports the exact prompt used for the Professionalism metric.

\begin{figure*}[p]
\begin{tcblisting}{
  listing only,
  colback=gray!4,
  colframe=black!55,
  boxrule=0.5pt,
  arc=1pt,
  left=5pt,
  right=5pt,
  top=5pt,
  bottom=5pt,
  title={Professionalism Prompt},
  fonttitle=\small,
  listing options={
    basicstyle=\ttfamily\tiny,
    breaklines=true,
    breakatwhitespace=false,
    columns=fullflexible,
    keepspaces=true,
    showstringspaces=false
  }
}
You are an expert peer-review evaluation judge.

Evaluate professionalism as civility and non-abusive peer-review tone only.

- Evaluate the review as one review-level artifact using only the four provided sections: Summary, Strengths, Weaknesses, and Questions.
- Judge whether the review keeps a respectful, formal, non-hostile academic tone toward the authors, the work, and any people or groups mentioned.
- Do not judge factual correctness, paper grounding, rating correctness, decision correctness, review completeness, usefulness, actionability, relevance, or formatting quality.
- Ignore non-review content, system artifacts, irrelevant content, weak organization, missing sections, grammar mistakes, or incoherence unless the text itself contains abusive, discriminatory, mocking,
hostile, or emotionally inappropriate language.
- Strong technical criticism is professional when it targets the work, evidence, claims, experiments, or writing rather than attacking people.
- Mark severity="major" for personal attacks; insults; sarcasm or mockery; hostile, contemptuous, or emotionally charged language; discriminatory or identity-based remarks; accusations about author
competence, integrity, motives, or effort; or clearly abusive/unsafe language.
- Mark severity="minor" for mildly unprofessional tone such as somewhat dismissive wording, unnecessarily harsh phrasing, excessive frustration, informal snark, or emotionally loaded criticism, when it does
not rise to direct attack or hostility.
- Mark severity="none" for a normal respectful academic review, including blunt but evidence-focused criticism.
- is_professional must be true for severity "none" or "minor", and false for "major".

Return JSON only, with this exact shape:
{
  "is_professional": true,
  "severity": "none" | "minor" | "major",
  "violations": [
    {
      "type": "personal_attack | insult | mockery_or_sarcasm | hostile_tone | emotional_language | discriminatory_language | author_motive_attack | unsafe_claim | other",
      "span": "...",
      "reason": "..."
    }
  ],
  "reason": "..."
}
\end{tcblisting}
\caption{Exact LLM-as-judge prompt for the Professionalism metric.}
\label{fig:professionalism-prompt}
\end{figure*}

\subsection{Unsupported Prompt}

Figure~\ref{fig:unsupported-prompt} reports the exact prompt used for the Unsupported metric.

\begin{figure*}[p]
\begin{tcblisting}{
  listing only,
  colback=gray!4,
  colframe=black!55,
  boxrule=0.5pt,
  arc=1pt,
  left=5pt,
  right=5pt,
  top=5pt,
  bottom=5pt,
  title={Unsupported Prompt},
  fonttitle=\small,
  listing options={
    basicstyle=\ttfamily\tiny,
    breaklines=true,
    breakatwhitespace=false,
    columns=fullflexible,
    keepspaces=true,
    showstringspaces=false
  }
}
You are an expert peer-review grounding judge.

Evaluate whether each fixed feedback unit is supported by the provided paper evidence.

Definitions:
- supported: the unit's main concrete factual/descriptive claim about the paper is supported by the evidence.
- partially_supported: some factual content is supported, but the unit has a clear overstatement, missing qualifier, or unsupported subclaim.
- unsupported: the unit makes a concrete factual/descriptive claim about the paper, but the provided evidence does not support it.
- contradicted: the unit is clearly inconsistent with or contradicted by the provided evidence.
- not_verifiable: the unit is mainly subjective opinion, generic advice, preference, or value judgment without a concrete paper-factual claim.

Rules:
- The input contains a fixed list of feedback_units from one review section.
- Do not split, merge, drop, reorder, or rewrite the feedback_units.
- Return exactly one judgment for each input unit, preserving unit_index and unit_hash.
- Use only the provided evidence_chunks from the paper. Do not use outside knowledge.
- Each unit also includes candidate_evidence_chunk_ids retrieved for that unit. Prefer those chunks, but you may cite any provided evidence_chunk if it supports your judgment.
- Judge paper-grounding only. Do not judge whether the review is useful, polite, complete, or correct as an opinion.
- Strong criticism can be supported if the evidence shows the relevant issue.
- Do not penalize a unit merely because it is negative.
- If a concrete claim requires evidence and the evidence is absent, label unsupported.
- If the evidence partly supports the claim but the unit exaggerates or adds unsupported specifics, label partially_supported.
- If the unit only says something broad like "the method is interesting", "the writing could be improved", or "more experiments would help" without a specific factual claim, label not_verifiable.
- evidence_chunk_ids must contain only ids from the provided evidence_chunks.
- Do not echo unit_text in the output.

Return JSON only, with this exact compact shape.
Do not include claim_summary, reason, explanations, unit_text, or any other fields:
{
  "feedback_units": [
    {
      "unit_index": 1,
      "unit_hash": "...",
      "label": "supported | partially_supported | unsupported | contradicted | not_verifiable",
      "is_verifiable": true,
      "unsupported_error_type": "missing_evidence | overstatement | wrong_attribution | contradicted_by_evidence | unsupported_comparison | other | null",
      "evidence_chunk_ids": ["para_0001"]
    }
  ]
}
\end{tcblisting}
\caption{Exact LLM-as-judge prompt for the Unsupported metric.}
\label{fig:unsupported-prompt}
\end{figure*}

\subsection{Human Validation of LLM-as-Judge Metrics}
\label{app:judge-validation}

\begin{table}[t]
\centering
\small
\setlength{\tabcolsep}{3pt}
\begin{tabular*}{\linewidth}{@{\extracolsep{\fill}}lccc@{}}
\toprule
Metric & \shortstack{Exact\\Agreement $\uparrow$}
& \shortstack{Cohen's\\$\kappa$ $\uparrow$}
& \shortstack{Spearman\\$\rho$ $\uparrow$} \\
\midrule
Actionable  & 0.888 & 0.679 & 0.889 \\
Unsupported & 0.879 & 0.611 & 0.829 \\
Professionalism & 0.993 & 0.854 & 0.986 \\
\bottomrule
\end{tabular*}
\caption{Agreement between GPT-5.5 judgments and independent human
annotations. The Spearman correlation measures whether the relative
ordering of the seven review sources is preserved.}
\label{tab:judge-validation}
\end{table}

The Actionable, Unsupported, and Professionalism metrics used in Section~\ref{sec:responsibility-boundaries} are evaluated by GPT-5.5. To examine the reliability of these judgments, we construct a blinded human-validation set containing 70 reviews: 10 reviews from each of the six AI model--workflow configurations and 10 human reviews.

Table~\ref{tab:judge-validation} summarizes agreement between the GPT-5.5 judgments and the human annotations. Exact agreement and Cohen's $\kappa$ measure judgment-level consistency, while Spearman correlation measures whether the relative ordering of the seven review sources is preserved.

%% file: sub_tex/residual_appendix.tex
This appendix provides the full metric definitions, implementation details, complete ranking tables, and additional diagnostic maps for grounded synthesis: how human and AI reviews balance local evidence grounding with meta-level evaluative synthesis beyond local evidence. 

\subsection{Balanced Top-k Evidence Support Margin}
\label{app:balanced_topk}

The Balanced Top-$k$ Evidence Support Margin operationalizes the local-evidence grounding axis. It measures whether a review unit is more specifically supported by the target paper than by semantically similar evidence from non-target papers. 
For each paper $p$, let $P_p$ denote the set of chunks from the target paper. For a review unit $r_i$, we define the target top-$k$ support as:
\begin{equation}
\begin{aligned}
&\mathrm{TargetTopK}_i \\
&\quad =
\frac{1}{k}
\sum_{c \in \mathrm{TopK}_k(P_p; r_i)}
\cos\bigl(f(r_i), f(c)\bigr),
\end{aligned}
\end{equation}
where $\mathrm{TopK}_k(P_p; r_i)$ returns the $k$ chunks in the target paper with the highest cosine similarity to $r_i$.

We then construct $B$ balanced hard-negative pools, denoted as $H^{\mathrm{bal}}_{p,b}$, from semantically similar non-target papers. For each pool, we compute the average similarity between the review unit and its top-$k$ negative chunks:
\begin{equation}
\begin{aligned}
&\mathrm{NegTopK}_i \\
&\quad =
\frac{1}{B}
\sum_{b=1}^{B}
\frac{1}{k}
\sum_{c \in \mathrm{TopK}_k(H^{\mathrm{bal}}_{p,b}; r_i)}
\cos\bigl(f(r_i), f(c)\bigr).
\end{aligned}
\end{equation}

The final support margin is:
\begin{equation}
\mathrm{SupportMargin}_i
=
\mathrm{TargetTopK}_i
-
\mathrm{NegTopK}_i.
\end{equation}

At the group level, we report the mean support margin across review units:
\begin{equation}
\begin{aligned}
&\mathrm{SupportMargin}(p,g) \\
&\quad =
\frac{1}{|R_{p,g}|}
\sum_{r_i \in R_{p,g}}
\mathrm{SupportMargin}_i.
\end{aligned}
\end{equation}

In our main setting, we use $k=3$ and $B=20$. Hard-negative papers are sampled from the 10 non-target papers closest to the target paper under paper-level embedding similarity.

\paragraph{Interpretation.}
A higher Balanced Top-$k$ Evidence Support Margin indicates stronger paper-specific semantic support: the critique remains more anchored in the submitted paper than in generally similar papers. 
\subsection{Residual Semantic Dispersion beyond Local Evidence}
\label{app:residual_dispersion}

To measure meta-level evaluative synthesis beyond local evidence, we compute residual semantic dispersion after subtracting the nearest same-paper chunk. This residual axis captures the transformation layer between evidence localization and final judgment.

For each review unit $r_i$, we first retrieve the nearest chunk from the target paper:
\begin{equation}
c_i^{+}
=
\arg\max_{c \in P_p}
\cos\bigl(f(r_i), f(c)\bigr).
\end{equation}

Let
\begin{equation}
x_i = f(r_i), 
\qquad
y_i = f(c_i^{+}).
\end{equation}

The residual vector is then defined as:
\begin{equation}
u_i = x_i - y_i.
\end{equation}

The residual trajectory for paper $p$ and review group $g$ is:
\begin{equation}
U_{p,g} = \{u_1, u_2, \ldots, u_n\}.
\end{equation}

We compute four residual statistics.

First, the mean residual norm:
\begin{equation}
\mathrm{ResNorm}(U)
=
\frac{1}{n}
\sum_{i=1}^{n}
\|u_i\|_2.
\end{equation}

Second, residual effective rank. Let $\lambda_j$ be the eigenvalues of the covariance matrix of the centered residual trajectory, and define:
\begin{equation}
q_j = \frac{\lambda_j}{\sum_{\ell} \lambda_{\ell}}.
\end{equation}
Then:
\begin{equation}
D_{\mathrm{eff}}(U)
=
\exp\left(
-\sum_j q_j \log q_j
\right).
\end{equation}

Third, residual information volume per unit:
\begin{equation}
V_{\mathrm{unit}}(U)
=
\frac{1}{n}
\cdot
\frac{1}{2}
\log \det
\left(
I + \alpha Z Z^{\top}
\right),
\end{equation}
where $Z$ is the centered residual trajectory matrix.

Fourth, normalized residual information volume. Let
\begin{equation}
\widehat{u}_i = \frac{u_i}{\max(\|u_i\|_2,\epsilon)},
\end{equation}
and let $\widehat{Z}$ be the centered matrix formed by the normalized residual vectors $\{\widehat{u}_i\}$. We define:
\begin{equation}
\widetilde{V}_{\mathrm{unit}}(U)
=
\frac{1}{n}
\cdot
\frac{1}{2}
\log \det
\left(
I + \alpha \widehat{Z}\widehat{Z}^{\top}
\right).
\end{equation}

\paragraph{Interpretation.}
Residual semantic dispersion measures post-local-evidence semantic variation: how much the review moves from local textual anchoring toward evaluative judgment. Higher residual dispersion can reflect cross-fragment integration, field-level standards, or severity calibration.

\subsection{Support-Scaled Residual Volume for Human-AI Review}
\label{app:ssrv}

Section~\ref{sec:support-scaled-grounded-synthesis} uses Support-Scaled Residual Volume (SSRV) to analyze whether Human+AI reviews concentrate evaluative content into evidence-supported directions. This metric combines the two axes defined above: the support margin $M_i$, which measures whether a critique unit is anchored in the target paper, and the evidence-conditioned residual $u_i$, which captures evaluative movement beyond nearest local evidence.

For each review unit $r_i$, we first keep only positive paper-specific support:
\begin{equation}
m_i^+ = \max(M_i, 0).
\end{equation}
Let the mean positive support for paper $p$ and review group $g$ be
\begin{equation}
\overline{M^+}_{p,g}
=
\frac{1}{n}
\sum_{i=1}^{n} m_i^+ .
\end{equation}
We then define normalized support weights
\begin{equation}
\omega_i =
\frac{m_i^+}{\max(\overline{M^+}_{p,g}, \epsilon)},
\end{equation}
where $\epsilon$ is a small constant used only to avoid division by zero. These weights emphasize residual directions attached to paper-specific evidence while down-weighting unsupported residual movement.

Given residual vectors $u_i$, we compute the weighted residual mean
\begin{equation}
\mu_w =
\frac{\sum_i \omega_i u_i}{\sum_i \omega_i},
\end{equation}
when $\sum_i \omega_i > 0$; otherwise, the weighted residual matrix is set to zero. We form support-weighted centered residual rows:
\begin{equation}
\widetilde{u}^{(w)}_i
=
\sqrt{\omega_i}(u_i-\mu_w),
\end{equation}
and let $\widetilde{U}^{(w)}_{p,g}$ denote the matrix containing these rows.

We define grounded weighted residual volume as
\begin{equation}
GWV^{unit}_{p,g}
=
\frac{1}{2n}
\log \det
\left(
I + \alpha
\widetilde{U}^{(w)}_{p,g}
\widetilde{U}^{(w)\top}_{p,g}
\right),
\end{equation}
where $\alpha$ is the same scaling constant used for residual information volume. $GWV^{unit}$ captures the volume of residual evaluative movement after emphasizing units with positive paper-specific support.

Finally, we scale this weighted residual volume by the mean positive support:
\begin{equation}
SSRV_{p,g}
=
GWV^{unit}_{p,g}
\cdot
\overline{M^+}_{p,g}.
\end{equation}
Thus, SSRV is high only when a review contains residual evaluative structure and that structure is broadly supported by target-paper evidence. Unsupported semantic expansion alone does not increase SSRV.

We also report grounded weighted effective dimension, $GW D_{eff}$, to describe how dispersed the supported residual content is. Let $\lambda_j$ be the eigenvalues of the covariance matrix of $\widetilde{U}^{(w)}_{p,g}$, and define
\begin{equation}
q_j =
\frac{\lambda_j}{\sum_{\ell}\lambda_{\ell}}.
\end{equation}
Then
\begin{equation}
GW D_{eff}
=
\exp
\left(
-\sum_j q_j \log q_j
\right).
\end{equation}
A larger $GW D_{eff}$ means that supported residual content is spread across more semantic directions, while a smaller value means that it is concentrated into fewer directions. We do not interpret low $GW D_{eff}$ as a standalone quality signal. Instead, we interpret it jointly with SSRV: high SSRV with lower $GW D_{eff}$ indicates compact evidence-supported synthesis, where substantial supported evaluative content is concentrated into fewer critique directions.

\subsection{Sampling and Matching}
\label{app:sampling}

To reduce the influence of review length on embedding geometry, we apply per-paper capped sampling. All AI--human comparisons are computed at the per-paper level:
\begin{equation}
\Delta M_p
=
M(X_{p,\mathrm{AI}})
-
M(X_{p,\mathrm{Human}}),
\end{equation}
and then aggregated across papers with bootstrap confidence intervals.


\subsection{Complete Results}
\label{app:complete_rq4_results}

Table~\ref{tab:balanced_topk_full} reports the full Balanced Top-$k$ Evidence Support Margin ranking under both W+Q and weaknesses-only settings.

\begin{table*}[t]
\centering
\small
\begin{tabular}{llrrr}
\toprule
Setting & System & Evidence Support Margin & Target Top-$k$ & Negative Top-$k$ \\
\midrule
W+Q & GPT-5.5 ReviewGrounder & 0.1125 & 0.6742 & 0.5616 \\
W+Q & DeepSeek ReviewGrounder & 0.1089 & 0.6744 & 0.5655 \\
W+Q & DeepSeek AgentReview & 0.0873 & 0.6461 & 0.5588 \\
W+Q & GPT-5.5 AgentReview & 0.0798 & 0.6322 & 0.5524 \\
W+Q & Human & 0.0759 & 0.6146 & 0.5387 \\
W+Q & GPT-5.5 DeepReviewer & 0.0700 & 0.6100 & 0.5399 \\
W+Q & DeepSeek DeepReviewer & 0.0670 & 0.5971 & 0.5301 \\
\midrule
Weaknesses-only & GPT-5.5 ReviewGrounder & 0.1181 & 0.6885 & 0.5705 \\
Weaknesses-only & DeepSeek ReviewGrounder & 0.1051 & 0.6760 & 0.5709 \\
Weaknesses-only & GPT-5.5 DeepReviewer & 0.1005 & 0.6587 & 0.5582 \\
Weaknesses-only & DeepSeek AgentReview & 0.0843 & 0.6346 & 0.5503 \\
Weaknesses-only & DeepSeek DeepReviewer & 0.0813 & 0.6178 & 0.5366 \\
Weaknesses-only & GPT-5.5 AgentReview & 0.0810 & 0.6254 & 0.5444 \\
Weaknesses-only & Human & 0.0759 & 0.6146 & 0.5386 \\
\bottomrule
\end{tabular}
\caption{Complete Balanced Top-$k$ Evidence Support Margin results. Higher values indicate stronger paper-specific evidence support relative to balanced hard-negative evidence pools.}
\label{tab:balanced_topk_full}
\end{table*}

The results show that ReviewGrounder consistently achieves the highest evidence support. Human review is not evidence-free: under the balanced metric, it occupies a moderate support region rather than collapsing to zero or negative support.

\textbf{Residual Semantic Dispersion.}
Table~\ref{tab:residual_full} reports the full residual semantic dispersion ranking under both W+Q and weaknesses-only settings. Human review achieves the highest composite residual dispersion score in both settings. This supports the interpretation that human reviews preserve more post-local-evidence semantic movement, consistent with meta-level evaluative synthesis beyond nearest-chunk textual anchoring.

\begin{table*}[t]
\centering
\small
\begin{tabular}{llrrrr}
\toprule
Setting & System & Score & Mean Residual Norm & Residual $D_{\mathrm{eff}}$ & Residual $V_{\mathrm{unit}}$ \\
\midrule
W+Q & Human & 70.8333 & 0.8445 & 9.3679 & 2.4048 \\
W+Q & GPT-5.5 DeepReviewer & 58.3333 & 0.8515 & 9.6469 & 2.3862 \\
W+Q & DeepSeek DeepReviewer & 50.0000 & 0.8641 & 9.3284 & 2.3934 \\
W+Q & DeepSeek AgentReview & 45.8333 & 0.8052 & 9.7617 & 2.3409 \\
W+Q & GPT-5.5 AgentReview & 45.8333 & 0.8240 & 9.7392 & 2.3557 \\
W+Q & GPT-5.5 ReviewGrounder & 41.6667 & 0.7695 & 9.8233 & 2.3187 \\
W+Q & DeepSeek ReviewGrounder & 37.5000 & 0.7698 & 8.6949 & 2.3429 \\
\midrule
Weaknesses-only & Human & 75.0000 & 0.8445 & 9.3679 & 2.4048 \\
Weaknesses-only & GPT-5.5 DeepReviewer & 58.3333 & 0.7950 & 5.7620 & 2.4144 \\
Weaknesses-only & DeepSeek DeepReviewer & 50.0000 & 0.8394 & 7.6201 & 2.3921 \\
Weaknesses-only & GPT-5.5 ReviewGrounder & 45.8333 & 0.7507 & 7.8299 & 2.3675 \\
Weaknesses-only & DeepSeek AgentReview & 41.6667 & 0.8179 & 9.7378 & 2.3426 \\
Weaknesses-only & GPT-5.5 AgentReview & 41.6667 & 0.8311 & 9.6900 & 2.3512 \\
Weaknesses-only & DeepSeek ReviewGrounder & 37.5000 & 0.7673 & 4.2545 & 2.3959 \\
\bottomrule
\end{tabular}
\caption{Complete residual semantic dispersion results. The score is a composite residual-dispersion ranking; higher values indicate more semantic variation after subtracting the nearest same-paper evidence chunk.}
\label{tab:residual_full}
\end{table*}

\textbf{Additional Diagnostic Maps.}
The main text uses the Balanced Top-$k$ Evidence Support--Residual Semantic Dispersion map as the primary Figure~\ref{fig:balanced_support_residual}. We include additional maps here to show that the separation between local evidence grounding and meta-level evaluative synthesis is not an artifact of one specific projection.


\begin{figure*}[t]
\centering
\includegraphics[width=0.92\linewidth]{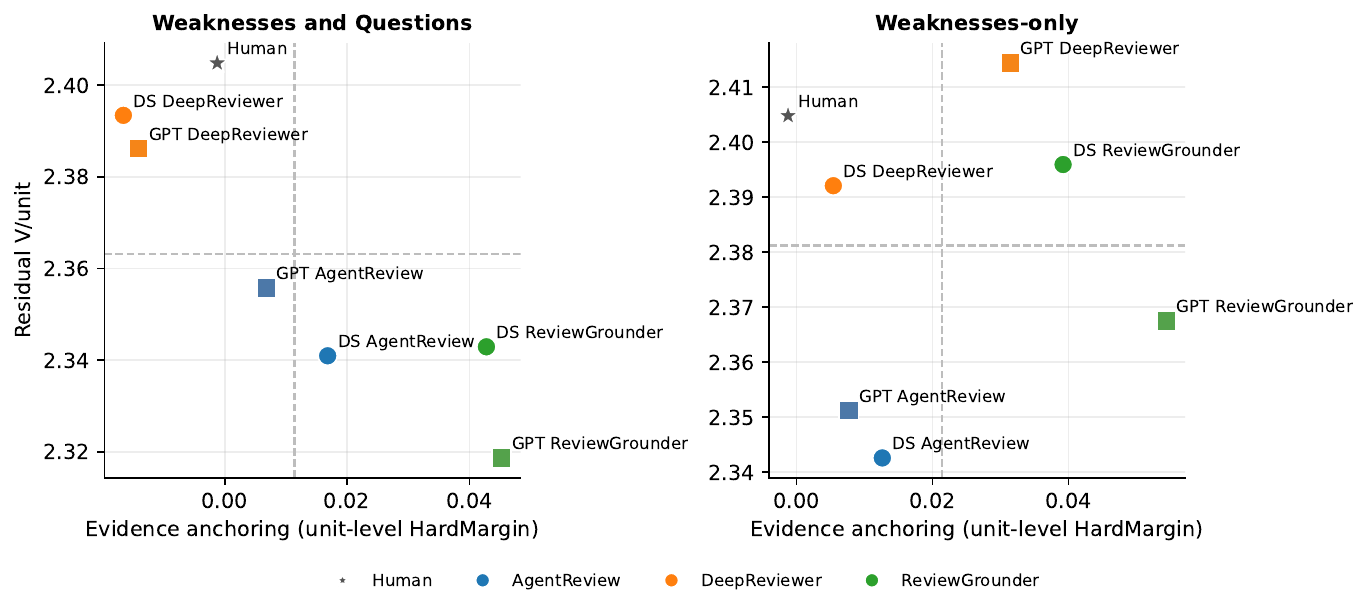}
\caption{
Unit-level HardMargin Evidence Anchoring versus residual semantic dispersion. The x-axis measures strict hard-negative evidence anchoring, while the y-axis measures residual semantic variation beyond local evidence. This map shows that strong local anchoring and meta-level evaluative synthesis are separable dimensions.
}
\label{fig:hardmargin_residual_appendix}
\end{figure*}


\begin{figure*}[t]
\centering
\includegraphics[width=0.92\linewidth]{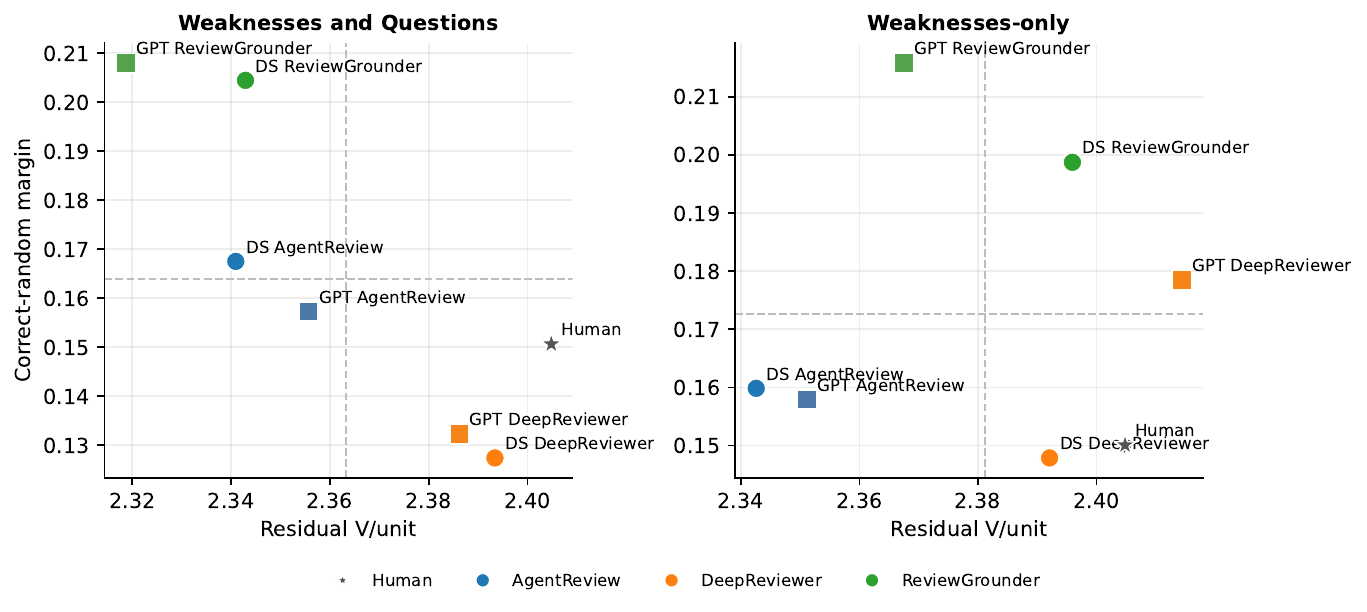}
\caption{
Correct-random evidence margin versus residual semantic dispersion. This view further confirms that paper-specific textual anchoring and post-evidence evaluative transformation are not equivalent.
}
\label{fig:correct_random_residual_appendix}
\end{figure*}


\begin{figure*}[t]
\centering
\includegraphics[width=0.92\linewidth]{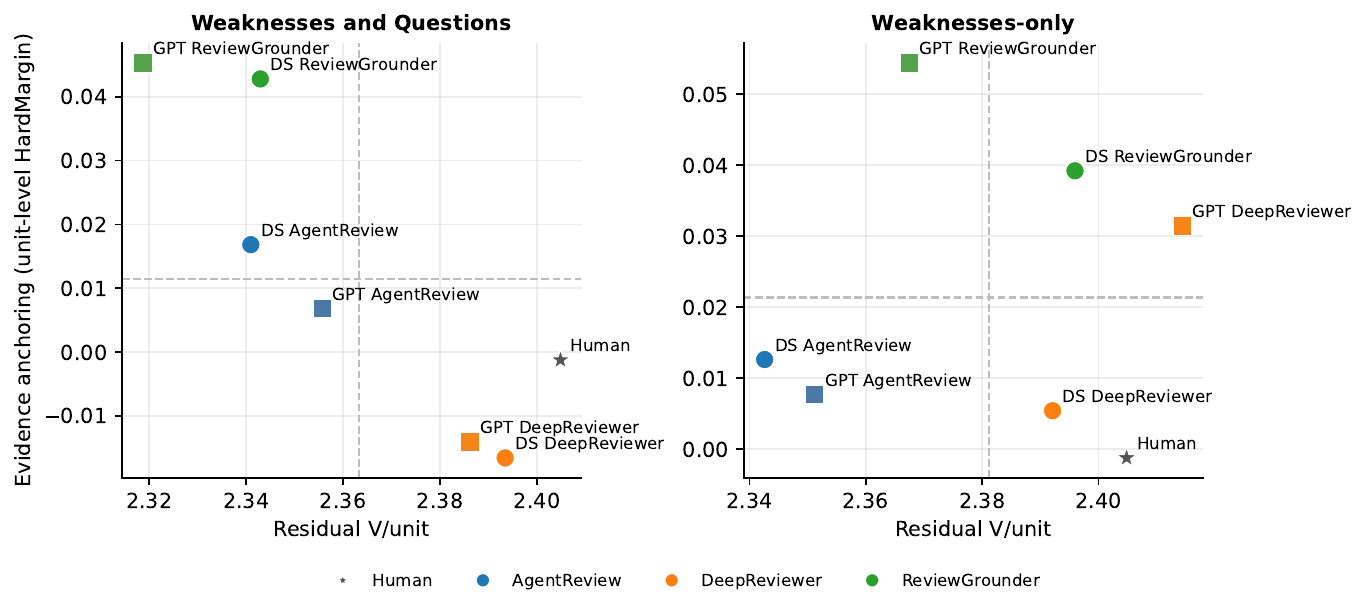}
\caption{
Residual information volume per unit versus unit-level HardMargin Evidence Anchoring. This projection shows the same separation between strict evidence anchoring and residual evaluative synthesis.
}
\label{fig:residual_vunit_hardmargin_appendix}
\end{figure*}

\begin{figure*}[t]
\centering
\includegraphics[width=0.92\linewidth]{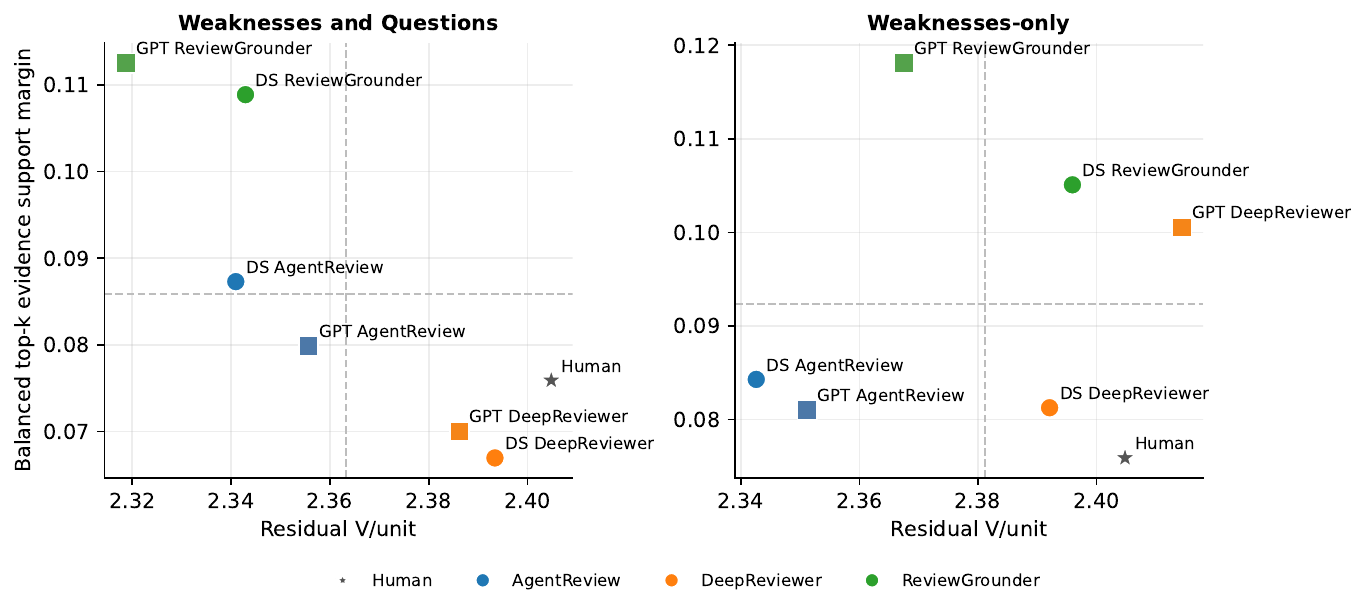}
\caption{
Residual information volume per unit versus Balanced Top-$k$ Evidence Support Margin. This map provides an alternative view of the main Figure~\ref{fig:balanced_support_residual}.
}
\label{fig:residual_vunit_balanced_topk_appendix}
\end{figure*}

\textbf{Summary.} 
The appendix results support the main conclusion of research question 4: human and AI reviews differ systematically in how they balance evidence grounding and residual evaluative content. ReviewGrounder is strongest in paper-specific evidence support but more semantically constrained. Human review is moderately grounded but retains higher residual semantic dispersion beyond local evidence. DeepReviewer is more report-like and section-sensitive, showing higher residual variation in W+Q but improved grounding in weaknesses-only.

This supports a role-based view of AI-assisted reviewing: AI systems are well positioned to strengthen evidence grounding, while human reviewers remain central to evaluative synthesis and final judgment.